\documentclass[twocolumn,trackchanges]{aastex701}

\usepackage[version=4]{mhchem}
\usepackage{booktabs}
\usepackage{multirow}
\usepackage{caption}
\usepackage{rotating}
\usepackage{float}
\usepackage{threeparttable}

\begin{document}

\title{Tracing methanol survival through collapse to planet-forming regions}

\author[0000-0002-3401-5660]{Julia~C. Santos}
\altaffiliation{51 Pegasi b Fellow}
\affiliation{Center for Astrophysics, Harvard \& Smithsonian, 60 Garden St., Cambridge, MA 02138, USA}
\email[show]{julia.santos@cfa.harvard.edu}  

\author[0000-0002-7433-1035]{Katerina Slavicinska} 
\altaffiliation{Current address: Division of Geological and Planetary Sciences, California Institute of Technology, Pasadena, CA 91125, USA}
\affiliation{Leiden Observatory, Leiden University, P.O. Box 9513, 2300 RA Leiden, The Netherlands}
\email{katslav@caltech.edu}

\author[0000-0001-8798-1347]{Karin~I. \"{O}berg}
\affiliation{Center for Astrophysics, Harvard \& Smithsonian, 60 Garden St., Cambridge, MA 02138, USA}
\email{koberg@cfa.harvard.edu}

\author[0000-0001-7591-1907]{Ewine~F. van Dishoeck}
\affiliation{Leiden Observatory, Leiden University, P.O. Box 9513, 2300 RA Leiden, The Netherlands}
\email{ewine@strw.leidenuniv.nl }

\author[0000-0002-9470-2358]{\L ukasz Tychoniec}
\affiliation{Leiden Observatory, Leiden University, P.O. Box 9513, 2300 RA Leiden, The Netherlands}
\email{tychoniec@strw.leidenuniv.nl}

\author[0000-0001-8227-2816]{Yao-Lun Yang}
\affiliation{Star and Planet Formation Laboratory,
RIKEN Pioneering Research Institute, Wako-shi, Saitama, Japan}
\email{yao-lun.yang@riken.jp}

\begin{abstract}

The inheritance of organic material from molecular clouds to planet-forming regions sets the initial chemical conditions for the formation of potentially habitable worlds, yet it remains unclear how much of the rich organic inventory observed in protostellar environments is ultimately incorporated into planet-forming disks. This issue is particularly important for methanol, a major constituent of interstellar ices and a key precursor to more complex prebiotic molecules. Here, we combine ALMA and JWST observations of water and methanol toward five solar-type protostars to perform the first direct comparison of \ce{CH3OH} abundances in cold envelope ices with those in the warm inner-envelope gas feeding the disk. We obtain self-consistent measurements across phases and find that the ice and gas ratios agree within uncertainties in four of the five sources. In the remaining source, an apparent excess of methanol vapor likely reflects preferential dust obscuration of the sublimated water. These results indicate that methanol abundances are largely preserved throughout transport across the protostellar envelope until reaching the material feeding planet-forming disks. Consequently, low-mass planet-forming regions may commonly inherit substantial volatile organic reservoirs from their parent cloud. Subsequent chemical processing and redistribution during disk evolution then shape the organic inventory of emerging planetary systems.

\end{abstract}



\section{Introduction} 

Planetary systems form from the ice, dust, and gas present in disks surrounding protostars. The composition and distribution of this material set the initial chemical conditions for forming planets, but the chemistry that shapes these reservoirs begins well before planetesimals themselves emerge. In dense molecular clouds, volatile species freeze out onto dust grains, forming mantles of frozen material known as interstellar ices. These icy grains are then transported through the collapsing protostellar envelope into the planet-forming disk, being exposed to evolving physical conditions as they move toward the central protostar \citep[e.g.,][]{Oberg2021}. In the warm inner envelope, where temperatures become high enough for ices to sublimate, the chemical contents of the ice mantles become accessible to gas-phase observations. These compact warm regions around low-mass protostars are typically referred to as hot cores, or sometimes hot corinos in the case of low-mass protostars.

Dozens of complex organic molecules \citep[COMs;][]{Herbst2009}, defined as carbon-bearing species with six or more atoms, have been detected in interstellar and protostellar environments in both the ice and gas phases \citep[e.g.,][]{McGuire2022, Jorgensen2020, vanDishoeck2025}. Many are thought to form through ice chemistry and subsequently sublimate in hot cores, implying that rich organic chemistry is already underway long before planet formation begins \citep[e.g.,][]{Herbst2009, Garrod2022, Cuppen2024}. However, it remains unclear how much of this early organic inventory survives protostellar collapse and reaches planet-forming disks. Establishing the extent of this survival is essential for determining the organic content at the onset of planet formation.

Methanol (\ce{CH3OH}) is a particularly important molecule for addressing this question. It is one of the main constituents of interstellar ices \citep{Boogert2015} and a key precursor to larger COMs \citep[e.g.,][]{Oberg2016, Chuang2016}, linking the simple molecules widespread in the interstellar medium to the more complex prebiotic organics found in comets, meteorites, and asteroid return samples \citep[e.g.,][]{Altwegg2016, Glavin2018, Naraoka2023, Mojarro2025}. Methanol forms predominantly through the hydrogenation of CO ice in dense prestellar cores \citep{Watanabe2002, Fuchs2009, Santos2022}, but its incorporation into icy bodies depends on how efficiently it is preserved as material flows from the collapsing envelope into the disk and subsequently assembles into planetesimals \citep{Drozdovskaya2014}. Although recent methanol observations in a warm disk suggest that it may be inherited from prestellar ices \citep{Booth2021}, direct and quantitative abundance comparisons across the intervening envelope stages are still lacking. It therefore remains unclear whether methanol abundances are conserved during the embedded protostellar phase or substantially altered by chemical processing during infall.

Direct observations of disks and cometary bodies do not, by themselves, reliably constrain the organic reservoir initially available during planet formation either. Disks yield a broad range of \ce{CH3OH}/\ce{H2O} ratios, from $\lesssim0.05$--$0.14\%$ in HL~Tau \citep{Soave2026} to $\sim8\%$ in V883~Ori \citep{Tobin2023,Jeong2025}, with similarly large variations among Solar System and interstellar comets \citep{Biver2024, Salazar-Manzano2026,Roth2026_ALMA,Roth2026_JWST,Biver2026}. This diversity may reflect observational effects, intrinsic source-to-source variation, and chemical processing and redistribution within disks. Earlier protostellar phases offer a more direct window into this initial methanol reservoir.

The degree of methanol survival can be determined by measuring molecular abundances before and after material passes through the protostellar envelope. If methanol is substantially processed during collapse, its abundance should differ between the cold envelope ices and the warm gas released in the inner envelope. A major obstacle, however, is the lack of a suitable reference molecule for comparing methanol abundances across physical states and evolutionary stages. Absolute column densities depend on geometry, emitting area, excitation conditions, and the total material along the line of sight, making them difficult to compare across physical states and spatial scales. Column-density ratios provide a more reliable alternative. In the gas phase, these ratios are commonly normalized to molecular hydrogen (\ce{H2}); however, \ce{H2} is poorly suited to ice observations because of its intrinsically weak infrared absorption features and its exceptionally low binding energy \citep{Boogert2015}. Moreover, gaseous \ce{H2} column density in protostellar envelopes must be inferred indirectly from dust emission, introducing uncertainties related to dust properties, temperature, and source structure, particularly on the compact inner-envelope scales where ices sublimate \citep[e.g.,][and references therein]{vanDishoeck2021}. Hot-core studies therefore often express gaseous column-density ratios relative to \ce{CH3OH}, whose high abundance and icy origin make it a convenient chemical reference \citep{Boogert2015, Ceccarelli2023}. However, this convention precludes a direct assessment of methanol itself.

We address this challenge by using water as a reference benchmark. Observations of its minor isotopologue, H$_2$$^{18}$O, mitigate complications such as telluric contamination, maser emission, and severe optical depth. As the dominant constituent of interstellar ices \citep{Boogert2015}, water provides a physically motivated and chemically robust reference for comparing the abundances of sublimated ice species across sources and between the ice and gas phases. Crucially, comparisons of gas-phase abundances of deuterated water to recent James Webb Space Telescope (JWST) ice measurements suggest that gaseous water column densities in hot cores predominantly trace the underlying ice reservoir, with little evidence for significant post-desorption reprocessing \citep{Slavicinska2024, Slavicinska2025_HDO}. This preservation is also found in chemical models without protostellar X-ray irradiation \citep{Aikawa2008, Garrod2022}. Although X-ray-driven chemistry can deplete gas-phase water \citep{Stauber2006, Notsu2021}, collapse models predict short $\sim10^2$ yr transit times for material in the warm ($T>100$ K) envelope, where water ice sublimates \citep{Aikawa2008, Visser2009}. Under sustained infall, this rapid transit would continuously replenish the warm-water reservoir, outpacing any such chemical depletion \citep{Aikawa2020}. Water therefore represents a powerful yet underutilized benchmark for ice-to-gas abundance comparisons, applicable not only to methanol but also to ice-derived molecules more broadly.

Using water as a common reference, we test whether methanol is preserved during the embedded protostellar phase. We combine observations from the Atacama Large Millimeter/submillimeter Array (ALMA) and JWST toward five low-mass protostars to perform the first direct, source-by-source comparison of \ce{CH3OH}/\ce{H2O} column-density ratios before and after sublimation. This comparison allows us to probe the degree to which methanol survives collapse within individual protostellar systems and to assess whether the diversity observed in more evolved disks and cometary material can plausibly originate during the embedded protostellar phase.

\section{Observations and methods}
This work combines ALMA and JWST observations toward five embedded low-mass protostars: BHR71-IRS1, L483, B1-c, HOPS108, and IRAS2A. Source properties and observational parameters are summarized in Appendix \ref{app:source}.

\subsection{ALMA observations}
\label{sec:alma_obs}
This study uses archival ALMA Band 5 observations from programs 2017.1.00693.S (PI: J. J\o rgensen), 2019.1.00171.S (PI: M. van 't Hoff), 2021.1.00319.S (PI: D. Harsono), and 2023.1.01393.S (PI: A. Coutens). The data were retrieved as standard ALMA pipeline products with primary-beam correction applied. The observations have angular resolutions of $\sim0.3-0.7^{\prime\prime}$, corresponding to physical scales of $\sim40-220$ au at the distances of the sources. All spectra were analyzed with the CASSIS package \citep{Vastel2015} assuming local thermodynamic equilibrium (LTE) and a fixed excitation temperature of $T_{\rm ex}=124$ K, consistent with previous analyses of some of the same datasets \citep{Jensen2019,vantHoff2022}. Spectral fits account for potential blending from molecular species commonly detected in hot cores. Fitting uncertainties were estimated from a grid-based $\chi^2$ analysis in which the column density and line width were varied while the source velocity was fixed to its manually determined best-fit value. The resulting $2\sigma$ confidence intervals were combined in quadrature with a 10\% absolute flux-calibration uncertainty, yielding typical uncertainties of $\sim25\%$ in $N$ and $\sim30\%$ in the FWHM.

A list of the water and methanol transitions used to derive column densities is presented in Appendix \ref{app:gas_obs}. In all sources, CH$_3$$^{18}$OH was either not covered or not detected. All transitions are estimated to be optically thin (Appendix \ref{app:gas_obs}). Column densities derived from minor isotopologues were converted to those of the main isotopologues using standard solar-neighborhood isotopic ratios \citep[\ce{^{16}O}/\ce{^{18}O} = 560 and \ce{^{12}C}/\ce{^{13}C} = 66;][]{Yan2023}. Lower \ce{^{12}C}/\ce{^{13}C} ratios (${\sim}$20--30) have been reported for several COMs toward protostars and disks \citep[e.g.,][]{Jorgensen2016, Jorgensen2018, Yamato2024}. If methanol were similarly enriched in \ce{^{13}C}, the gas-phase \ce{CH3OH}/\ce{H2O} ratios derived from \ce{^{13}CH3OH} would be overestimated by a factor of ${\sim}$2--3. However, there is currently little evidence for \ce{^{13}C} enrichment in methanol: its \ce{^{12}C}/\ce{^{13}C} ratios toward IRAS~16293 (A and B) and comet 67P/Churyumov-Gerasimenko (henceforth 67P) are consistent with the ISM and solar values, respectively \citep{Jorgensen2018, Manigand2020, Altwegg2020}, and the \ce{^{13}CH3OH}/\ce{CH3^{18}OH} ratios measured toward several protostars are consistent with the ISM value \citep{Busch2025}.

For the sources where methanol is traced by \ce{^{13}CH3OH}, varying $T_{\rm ex}$ between 100 and 250 K changes the derived \ce{CH3OH}/\ce{H2O} column-density ratio by at most a factor of 1.5. HOPS108 is more sensitive to $T_{\rm ex}$ because of the higher $E_{\rm up}$ of its \ce{CH3OH} lines. Fitting these with $T_{\rm ex}$ as a free parameter yields $T_{\rm ex} \sim 138$ K, close to the adopted value, and changes the \ce{CH3OH}/\ce{H2O} ratio by a factor of 1.6. Its gas-phase ratio is nevertheless subject to larger systematic uncertainties than those of the other sources. Future observations with a uniform spectral setup, covering water and methanol minor-isotopologue transitions of similar upper-level energies in all sources, would reduce these systematic uncertainties.

\subsection{JWST observations}
We use NIRSpec and MIRI observations from JWST programs 1236 (PI: M. Ressler), 1290 (PI: E. van Dishoeck), 2151 (PI: Y.-L. Yang), 5804 (PI: T. Megeath), and 6161 (PI: K. Slavicinska). The reduction and spectral extraction of B1-c (NIRSpec and MIRI) and IRAS2A (MIRI) are described by \citet{Chen2024} and \citet{Rocha2024}, respectively, and the IRAS2A NIRSpec reduction is described in \citet{Brunken2024}. We reduced the L483 data with JWST pipeline version 1.19.1 \citep{Bushouse2023_1191}, using the calibration reference data system \citep[CRDS;][]{Greenfield2016} contexts jwst\_1364.pmap and jwst\_1413.pmap for NIRSpec and MIRI, respectively, and the default pipeline settings. We removed the MIRI sky background pixel by pixel; no background subtraction was applied to the NIRSpec data. The BHR71-IRS1 MIRI reduction is described by \citet{Tychoniec2026}, while its NIRSpec data were reduced following the L483 procedure. HOPS108 MIRI data was reduced with pipeline version 1.18.1 \citep{Bushouse2023_1181}, CRDS context jwst\_1364.pmap, and the default pipeline and background settings.

The IRAS2A NIRSpec data were extracted with a 0.8" aperture centered on the brightest pixel at 5 $\mu$m. The BHR71-IRS1 and L483 data were extracted with apertures centered on the brightest pixel at 5 $\mu$m using apertures of 1" for the NIRSpec data and 1.3" for the MIRI data to account for differences between the point spread functions of these two instruments \citep{Law2023_2,Federman2024}. The HOPS108 MIRI data were extracted with an aperture centered on the brightest pixel with a variable diameter of 2$\times$$\lambda$/D.

For the sources where the \ce{CH3OH} column density was obtained from the 3.3-3.6 $\mu$m absorption complex, the complex was first extracted from the red wing of the 3 $\mu$m \ce{H2O} band by fitting a third-order polynomial local continuum over the 3.25-3.75 $\mu$m region (Appendix \ref{app:ice_obs}). The extracted optical depth spectrum was then fit using non-linear least squares to optimize the scaling factors for the \ce{CH3OH} and \ce{NH3} component. For the \ce{CH3OH} component, a laboratory spectrum of pure \ce{CH3OH} ice previously published in \cite{Slavicinska2024} was used. For the \ce{NH3} component, a Gaussian with the same parameters as \cite{Boogert2022} ($\mu$=2881.84 cm$^{-1}$, $\sigma$=38.94 cm$^{-1}$) was used. The \ce{CH3OH} ice column density was then calculated by integrating the 9.7 $\mu$m band in the \ce{CH3OH} laboratory spectrum scaled via the least squares fit and applying a band strength of 1.62$\times$10$^{-17}$ cm molec$^{-1}$ \citep{Hudson2024}.

For HOPS108, the 9.7 $\mu$m feature was extracted by fitting a fourth-order polynomial local continuum over the 8.5-10.2 $\mu$m region (Appendix \ref{app:ice_obs}). The extracted optical depth spectrum was then fit using non-linear least squares to optimize the peak position, width, and intensity of a Gaussian profile. The \ce{CH3OH} ice column density was then calculated by integrating the Gaussian fit and applying a band strength of 1.62$\times$10$^{-17}$ cm molec$^{-1}$ \citep{Hudson2024}. For B1-c, the \ce{CH3OH} ice column density from \cite{Chen2024} was scaled to account for differences in band strengths so that all of the \ce{CH3OH} ice column densities in this work were calculated with the same band strengths.

The \ce{H2O} ice column densities were obtained via a similar fitting method to that described in \cite{boogert2008} and recently applied to JWST spectra by \cite{Rocha2024} and \cite{Chen2024}. A global continuum was fit over the entire 5-28 $\mu$m MIRI range using a spline function, and silicate models generated with the \texttt{OPTOOL} package \citep{Dominik2021} using laboratory optical constants of olivine and pyroxene \citep{Dorschner1995} were subtracted with a by-eye fit. Pure \ce{H2O} ice laboratory spectra from \cite{Slavicinska2024} were then scaled by eye to the remaining absorption across 10-17 $\mu$m, and a band strength of 3.2$\times$10$^{-17}$ cm molec$^{-1}$ \citep{Bouilloud2015,Hudgins1993} was applied to calculate the column density.

The errors on the \ce{CH3OH} ice column densities were estimated by comparing the difference between the column densities obtained from the 3.5 $\mu$m and 9.7 $\mu$ features ($\sim$25-40\%). The errors on the \ce{H2O} ice column densities were estimated following a similar procedure to \cite{Slavicinska2025_HDO} where ``upper'' and ``lower'' limits to reasonable global continua were defined.

\section{Results}

\subsection{Gas-phase observations}
Gas-phase column densities were derived from optically thin molecular emission. We account for beam dilution using emitting areas inferred from the molecular sublimation radii, as described in Section \ref{sec:results_spatialscale}. To minimize the risk of line-opacity effects, we preferentially use minor isotopologues: H$_2$$^{18}$O for water toward all sources and \ce{^{13}CH3OH} for methanol, except toward L483 and HOPS108. Minor water isotopologues also avoid complications from maser emission and telluric contamination that affect the main isotopologue. In L483, the only detected \ce{^{13}CH3OH} transition is affected by uncertainties in the continuum placement and possible self-absorption. We therefore consider this line unreliable and adopt the column density reported by \citep{Jacobsen2019}, adjusted to match our assumptions regarding source size and beam dilution. In HOPS108, the available transitions of the minor methanol isotopologues are intrinsically weak ($E_\mathrm{up}>270$~K and $A_\mathrm{ij}\lesssim1\times10^{-5}$~s$^{-1}$), none of which are detected, and their upper limits do not meaningfully constrain $N$(\ce{CH3OH}). We therefore use lines from the main \ce{CH3OH} isotopologue in this source.

To verify that the \ce{CH3OH} and \ce{^{13}CH3OH} transitions used here are optically thin, we estimate their optical depths from their continuum-subtracted peak brightness temperatures, adopting an excitation temperature of 124~K and accounting for beam dilution (Appendix \ref{app:gas_obs}). All transitions yield $\tau\lesssim0.1$, and remain so when the excitation temperature is varied between 100 and 250~K. The H$_2$$^{18}$O transition considered here is similarly expected to remain optically thin under typical inner-envelope conditions \citep{Visser2013}.

\begin{figure*}[htb!]
\centering
\includegraphics[width=\textwidth]{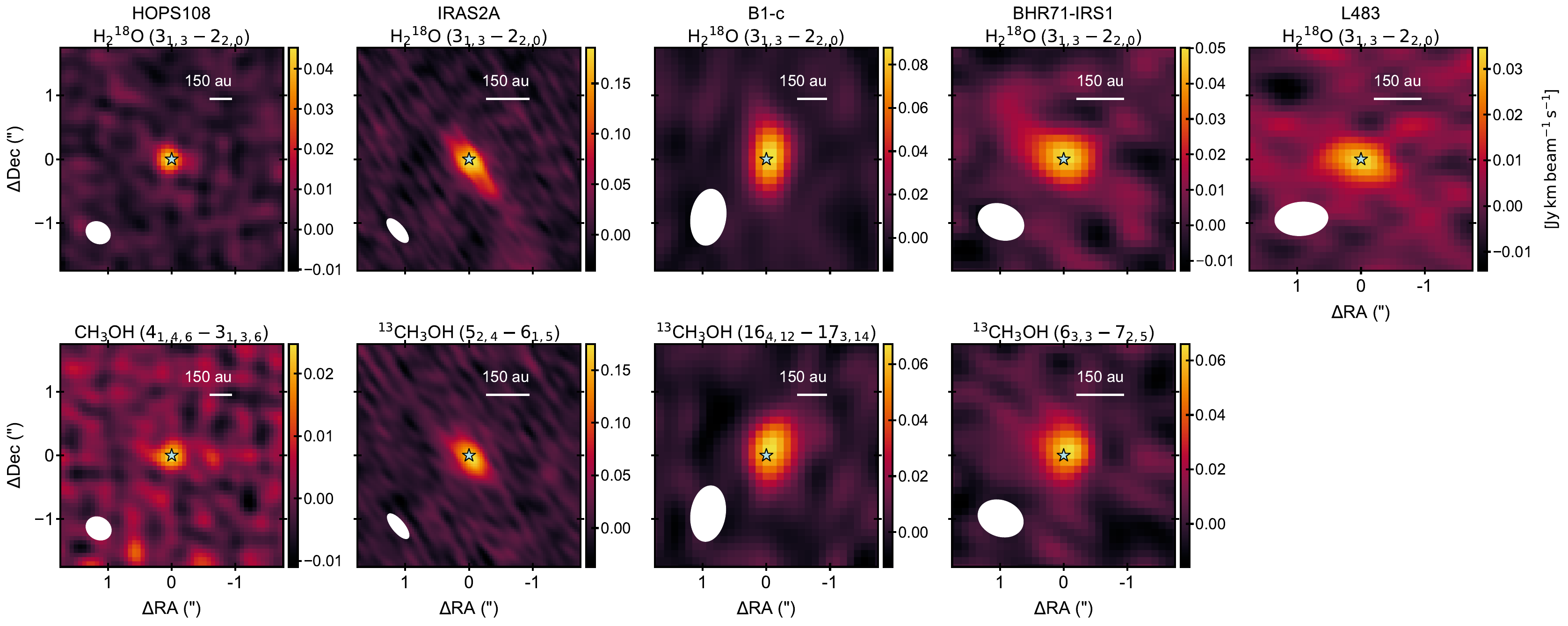}
\caption{Integrated intensity maps of representative water and methanol lines in the five sources studied here. The integration limits are set to [-2, 2] km s$^{-1}$ relative to the sources’ systemic velocities. The star denotes the peak continuum intensity. The beam size and a 150 au scale bar are shown in the lower-left and upper-right corners, respectively.}
\label{fig:mom0}
\end{figure*}

\begin{figure}[htb!]
\centering
\includegraphics[width=0.48\textwidth]{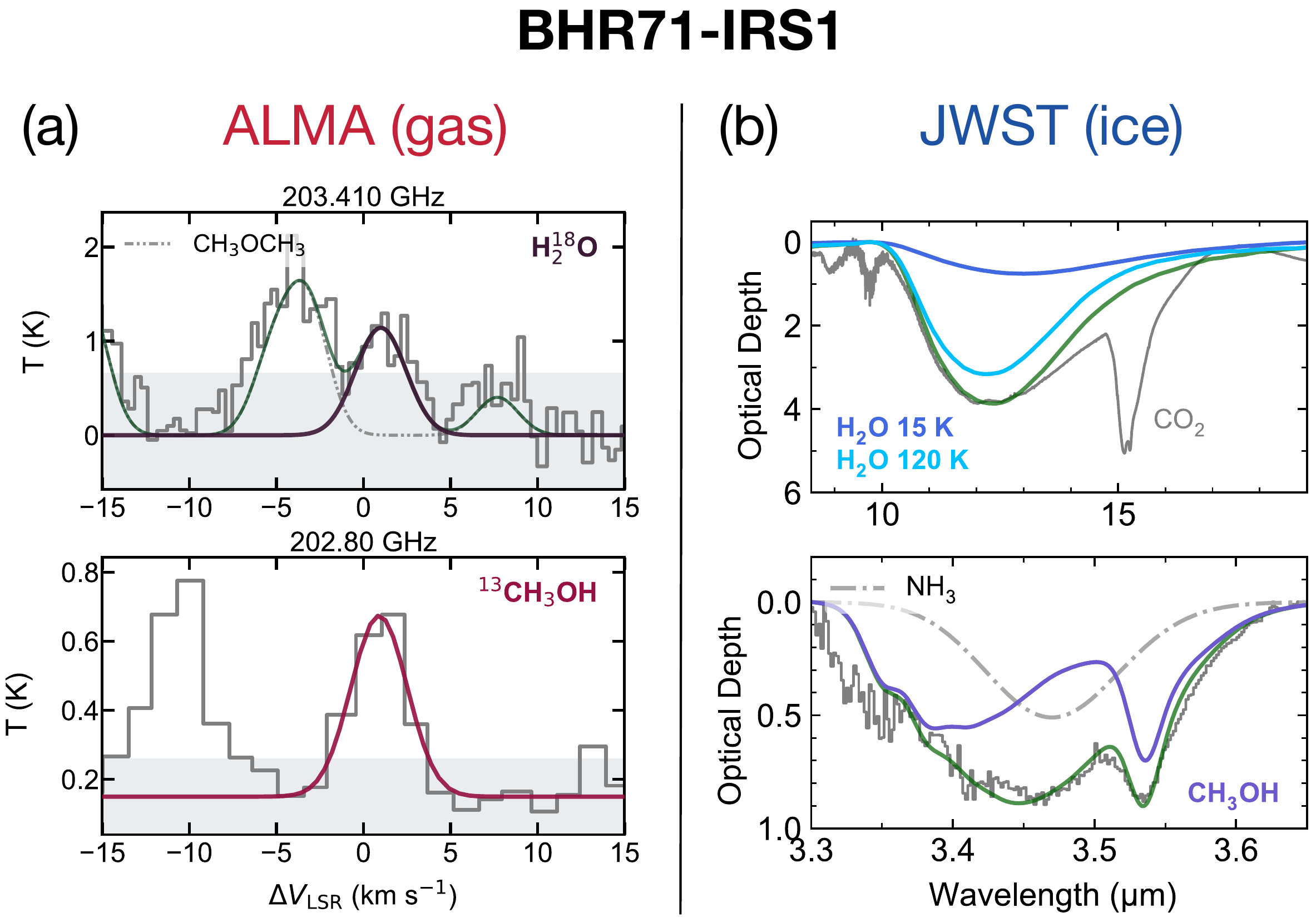}
\caption{(a) Observed spectra towards BHR71-IRS1 centered on the main water and methanol lines, overlaid with the best-fit LTE models. The gray shaded area marks the 3$\sigma$ threshold. (b) Observed IR spectra of the water and methanol lines used to derive the column densities toward BHR71-IRS1, overlaid with fits of laboratory data and Gaussian models. For both panels, where relevant, blended features are shown as gray lines and the combined model as a solid green line.}
\label{fig:fits_alma_jwst_bhr71}
\end{figure}

The integrated intensity maps of the transitions used to derive the column densities are shown in Figure~\ref{fig:mom0}. Across the sample, the water and methanol emission is mostly compact and unresolved, indicating that both species predominantly trace warm inner-envelope gas released through the thermal sublimation of ices. The extracted spectra and corresponding best-fit models are shown in Figure~\ref{fig:fits_alma_jwst_bhr71}(a) for BHR71-IRS1 as an example, with the fits for all sources and their parameters presented in Appendix \ref{app:gas_obs}. The models account for potential contamination from other molecules common in hot cores. Gaseous H$_2$$^{18}$O column densities have previously been derived from the same datasets for L483, BHR71-IRS1, and B1-c \citep{Jensen2019,vantHoff2022}, and agree with our values to within 30\% after adopting consistent source size assumptions.

\subsection{Ice-phase observations}
Figure~\ref{fig:fits_alma_jwst_bhr71}(b) shows the ice absorption spectra used to derive the column densities in optical-depth scale towards BHR71-IRS1, as an example. The fits to all sources are presented in Appendix \ref{app:ice_obs}. The optical-depth spectra were derived following continuum fitting and subtraction of the silicate components, which are also presented in Appendix \ref{app:ice_obs}.

The 3.54 $\mu$m \ce{CH3} symmetric stretching mode of \ce{CH3OH} is detected in the JWST spectra of all five of the investigated sources. This band is a component of the 3.3-3.6 $\mu$m absorption complex, which is found on the red wing of the broad 3 $\mu$m \ce{H2O} ice feature and consists of multiple \ce{CH3OH} ice \ce{CH3} stretching modes blended with a Gaussian-like \ce{NH3} hydrate profile. This feature is often the preferable means of measuring \ce{CH3OH} ice column densities compared to the 9.7 $\mu$m C-O stretching mode, whose profile can suffer from saturation and extraction uncertainties because of its direct overlap with the exceptionally deep and broad 10 $\mu$m silicate dust feature \citep{Bottinelli2010}. In three of the five sources (IRAS2A, BHR71-IRS1, L483), the 3.3-3.6 $\mu$m absorption complex can be reliably extracted from the 3 $\mu$m \ce{H2O} wing. For these sources, we followed the fitting procedure similar to \cite{Boogert2022} and fit the region by combining a laboratory spectrum of pure \ce{CH3OH} ice with a Gaussian profile representing \ce{NH3} hydrates.

In the case of B1-c, although the 3.54 $\mu$m \ce{CH3OH} band is detected just above the noise level, the remainder of the absorption complex is not observed as the flux falls below detectable levels $<$3.5 $\mu$m in this deeply embedded source. In the case of HOPS108, the 3.54 $\mu$m mode is also observed, but strong 3.3 and 3.4 $\mu$m PAH emission bands cover the entire datacube, precluding reliable extraction of the absorption complex from the 3 $\mu$m \ce{H2O} wing. Thus, for these two sources, the \ce{CH3OH} ice column density is derived from the 9.7 $\mu$m feature. For B1-c, we adopt the \ce{CH3OH} column density derived from JWST data by \cite{Chen2024} but correct it to utilize more recently published band strengths. For HOPS108, we use a procedure similar to that of \cite{Chen2024}, where the 9.7 $\mu$m band is first extracted via a local continuum and then fit with a Gaussian.

Because the 3 $\mu$m \ce{H2O} band is saturated to varying degrees or obscured by warm foreground dust emission toward all of the sources, we use the 12 $\mu$m libration band to quantify the \ce{H2O} ice column densities. This band was previously analyzed toward B1-c by \cite{Chen2024} and IRAS2A by \cite{Rocha2024}, so we adopt their column densities here. For the remaining sources, we use a similar procedure as these works by defining a global continuum over the 5-28 $\mu$m range, subtracting the silicate dust contribution from the spectrum, and fitting the 12 $\mu$m band with a combination of cold (15 K) and warm (120 K) \ce{H2O} ice laboratory data.

\subsection{Spatial scale correction}
\label{sec:results_spatialscale}

Comparing ice- and gas-phase column-density ratios requires accounting for the different spatial scales probed by JWST and ALMA. ALMA traces warm molecular gas confined to the inner envelope, whereas JWST measures ice absorption integrated along the full line of sight toward the protostar. We therefore apply physically motivated corrections to both the gas- and ice-phase ratios to place them on a more comparable spatial footing. The complete methodology, including all adopted parameters and equations, is described in Appendix \ref{app:spatial_corr}; here we summarize the approach.

For the ALMA measurements, we correct for differential beam dilution of methanol and water caused by their distinct sublimation radii. We estimate the emitting radius of each molecule using a spherically symmetric power-law envelope model anchored to the empirical relation between the 100 K radius and bolometric luminosity \citep{Bisschop2007, vantHoff2022}. Molecular sublimation radii are derived from first-order Polanyi-Wigner desorption simulations using warm-up rates representative of protostellar envelopes \citep{Garrod2006_MF, Garrod2022} and experimentally determined desorption parameters for pure \ce{CH3OH} and \ce{H2O} ices \citep{Minissale2022, Narayanan2025}. These radii are then combined with the source distances and synthesized beam sizes to derive source-specific corrections to the gas-phase \ce{CH3OH}/\ce{H2O} column-density ratios.

For the JWST ice measurements, we correct for the different radial extents of the \ce{CH3OH} and \ce{H2O} ice reservoirs. We assume a power-law density profile and uniform ice abundances within reservoirs bounded internally by thermal desorption and externally by the minimum visual extinction required for ice formation. The outer boundaries are set by observational extinction thresholds \citep{Boogert2015}, while the inner boundaries are determined from the desorption estimates described above. We then calculate the relative line-of-sight contributions of the two ice reservoirs separately for each source.

The resulting ice- and gas-phase \ce{CH3OH}/\ce{H2O} column-density ratios are listed in Table~\ref{tab:ch3oh_h2o_ratios}. The values before and after correction for the different spatial scales are compared in Appendix \ref{app:ratios_corr}.

\begin{table}[htb!]
\centering
\caption{Column density ratios of \ce{CH3OH}/\ce{H2O} in the gas and ice toward the same protostellar envelopes, corrected for spatial scale.}
\begin{threeparttable}
\begin{tabular}{lcc}
\toprule
       &  \multicolumn{2}{c}{$N(\mathrm{CH_3OH})/N(\mathrm{H_2O})$}\\
Source &  gas & ice \\
\midrule
HOPS108 & $0.13 \pm 0.04$ \tnote{a} & $0.14 \pm 0.06$ \\
IRAS2A & $0.18 \pm 0.07$ & $0.16 \pm 0.06$ \\
BHR71-IRS1 & $0.20 \pm 0.07$ & $0.15 \pm 0.07$\\
L483 & $0.4 \pm 0.1$ & $0.4 \pm 0.2$\\
B1-c & $0.7 \pm 0.3$ \tnote{b} & $0.15 \pm 0.05$\\
\bottomrule
\end{tabular}
\begin{tablenotes}
\footnotesize
\item[a] Gas $N$(\ce{CH3OH}) values derived from optically thin \ce{^{12}CH3OH} transitions.
\item[b] Should be interpreted as an upper limit (see text).
\end{tablenotes}
\end{threeparttable}
\label{tab:ch3oh_h2o_ratios}
\end{table}

\subsection{Ice vs gas ratios}
\label{sec:ice_vs_gas}

\begin{figure*}[htb!]
\centering
\includegraphics[width=0.75\textwidth]{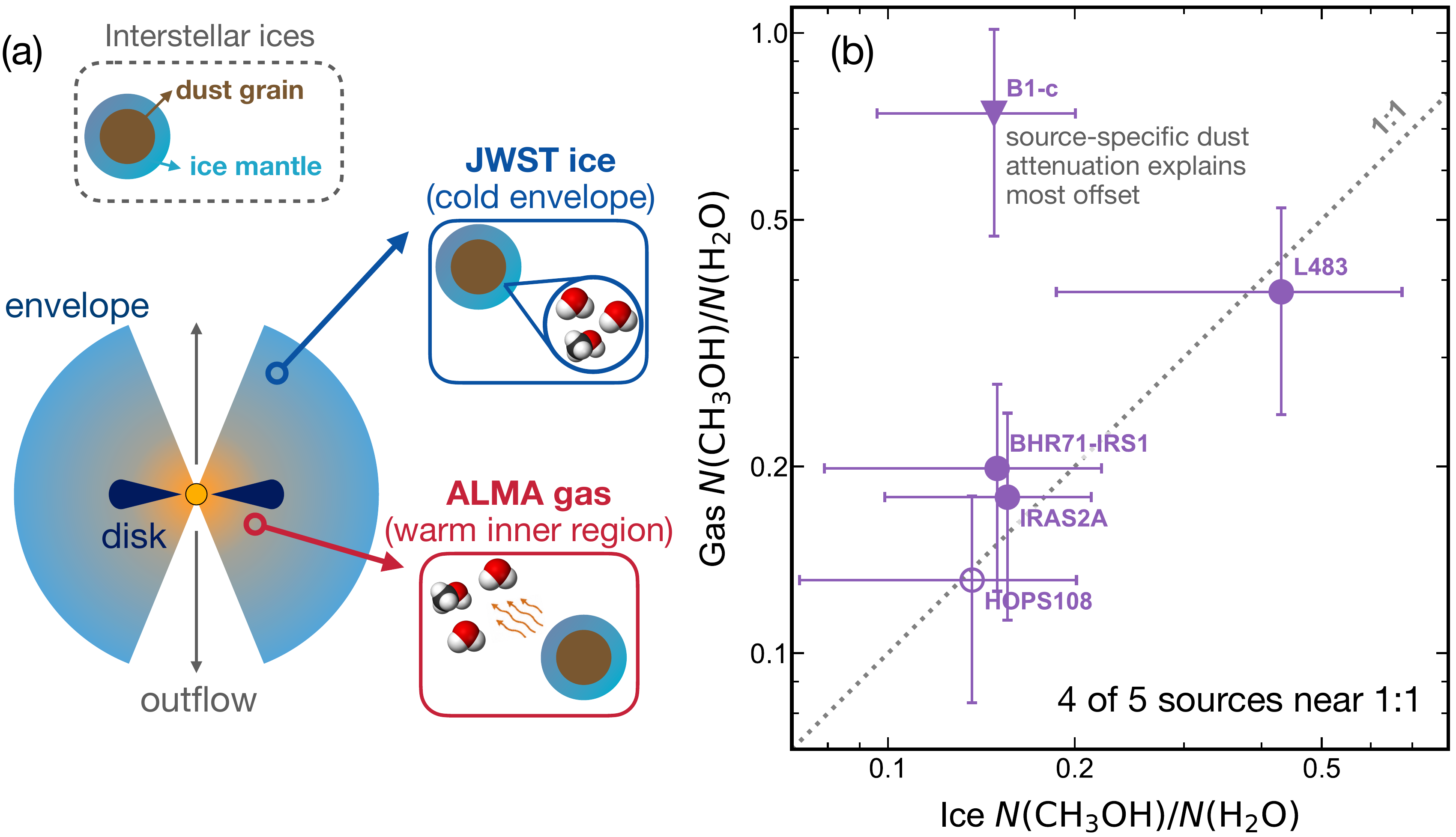}
\caption{(a) Schematic of the regions probed by the two observatories. JWST trace the cold envelope ices, whereas ALMA traces the material after ice sublimation in the warm inner envelope feeding the disk. The schematic is not to scale. (b) Gas- versus ice-phase $N$(\ce{CH3OH})/$N$(\ce{H2O}) ratios toward the five protostars, corrected for the different spatial scales traced by ALMA and JWST. The dotted line indicates a gas-to-ice ratio of 1. HOPS108 is shown with an open marker because its gas-phase methanol column density was derived from optically thin \ce{^{12}CH3OH}, rather than \ce{^{13}CH3OH} as for the other sources. B1-c is depicted by a downward-facing triangle because its elevated gas-phase ratio can largely be explained by preferential dust attenuation of the water emission.}
\label{fig:ch3oh_h2o_ratios}
\end{figure*}

The resulting $N$(\ce{CH3OH})/$N$(\ce{H2O}) ratios measured in the distant, cold ice and inner, warm gas toward the same five low-mass protostars is shown in Fig. ~\ref{fig:ch3oh_h2o_ratios}. Panel (a) shows a schematic of the material probed by the two telescopes, and panel (b) presents the resulting source-by-source comparison.

The gas- and ice-phase ratios agree within their uncertainties toward four sources: IRAS2A, BHR71-IRS1, L483, and HOPS108. B1-c is the sole exception, with a gas-phase ratio approximately five times higher than its ice counterpart, in the opposite direction as what would be expected if \ce{CH3OH} were destroyed during collapse. Modeling presented in Appendix \ref{app:B1-c} indicates that this discrepancy can largely be explained by differential dust obscuration, which preferentially attenuates the more compact \ce{H2O} emission and thereby artificially elevates the gas-phase ratio. B1-c is the only source in our sample expected to be substantially affected by this bias because it combines an especially massive envelope, which favors high dust columns, with a relatively low luminosity, which confines sublimated \ce{H2O} to a compact region particularly vulnerable to obscuration. Given this susceptibility and the direction of the discrepancy, its inferred gas-phase \ce{CH3OH}/\ce{H2O} ratio should be regarded as an upper limit.

\section{Discussion}

\subsection{A direct quantification of methanol survival}

By measuring \ce{CH3OH}/\ce{H2O} in both ice and gas toward the same protostellar systems, this study provides the first source-by-source empirical test of methanol survival during protostellar collapse. For IRAS2A, BHR71-IRS1, L483, and HOPS108, the gas- and ice-phase ratios agree within their uncertainties. B1-c alone shows an elevated gas-phase \ce{CH3OH}/\ce{H2O} ratio, opposite to the decrease expected if methanol were destroyed during collapse, which can be largely explained by preferential dust attenuation of the \ce{H2O} emission (an effect that should be substantial only for this source; Appendix \ref{app:B1-c}). Thus, any trajectory-dependent processing predicted by multidimensional collapse models \citep{Visser2009,Drozdovskaya2014,Furuya2017} must have only a small effect, with changes of up to approximately a factor of two remaining compatible with our uncertainties. These results provide direct empirical evidence that methanol reaches the warm inner envelope with its abundance relative to water largely preserved. 

The distribution of ice-phase \ce{CH3OH}/\ce{H2O} ratios measured here overlaps with that observed toward background stars probing molecular clouds \citep[see below;][]{Oberg2011,Boogert2015,McClure2023}. Because these lines of sight sample cloud ices prior to star formation, this agreement supports the interpretation that our measurements trace the organic ice reservoir present at the onset of collapse. For certain source geometries, protostellar ice absorption observed with JWST may be weighted toward irradiated outflow cavity walls \citep[e.g.,][]{Thompson2026}. However, the consistency with the cloud measurements suggests that any such weighting does not substantially alter the inferred ratios.

These observations demonstrate limited processing of methanol relative to water as material moves from cloud-like envelope ices into the warm disk-feeding region. Because water is thought to be largely inherited from clouds into disks \citep[e.g.,][]{Cleeves2014}, this favors an interpretation in which methanol likewise survives collapse. 

These observations demonstrate limited processing of methanol relative to water as material moves from cloud-like envelope ices into the warm disk-feeding region. The inheritance of water is supported by both models and observations. Disk chemistry alone cannot reproduce the deuterium enrichment of Solar System water, implying that a substantial fraction was inherited from the parent cloud \citep{Cleeves2014}, while HDO/\ce{H2O} and \ce{D2O}/HDO ratios in the warm inner envelopes of protostars (and their agreement with protostellar ice-phase HDO/\ce{H2O} ratios) are consistent with water formed in cold prestellar conditions and largely preserved through collapse \citep[e.g.,][]{Persson2014, Coutens2014, Jensen2019, Jensen2021, Slavicinska2024, Slavicinska2025_HDO}. Deuterium-enriched water has also been measured in the warm disk around V883 Ori \citep{Tobin2023, Leemker2025} and in comet 67P \citep{Altwegg2017}. Likewise, the high D/H ratios of gas-phase methanol in hot cores are generally taken as evidence of a prestellar origin \citep[e.g.,][]{Jorgensen2018, Taquet2019}. However, D/H ratios trace the molecules that survive, but retain no record of molecules destroyed without subsequent reformation. Our ice–gas comparison provides this missing constraint, showing that methanol is not only inherited but that its abundance relative to water is largely preserved during collapse. That, combined with the widespread detection of abundant methanol ice toward low-mass protostars \citep{Boogert2015}, suggests that substantial volatile organic reservoirs may be a common initial condition for planet-forming systems.

\subsection{Implications for planet-forming organic reservoirs}

\begin{figure*}[htb!]
\centering
\includegraphics[scale=0.5]{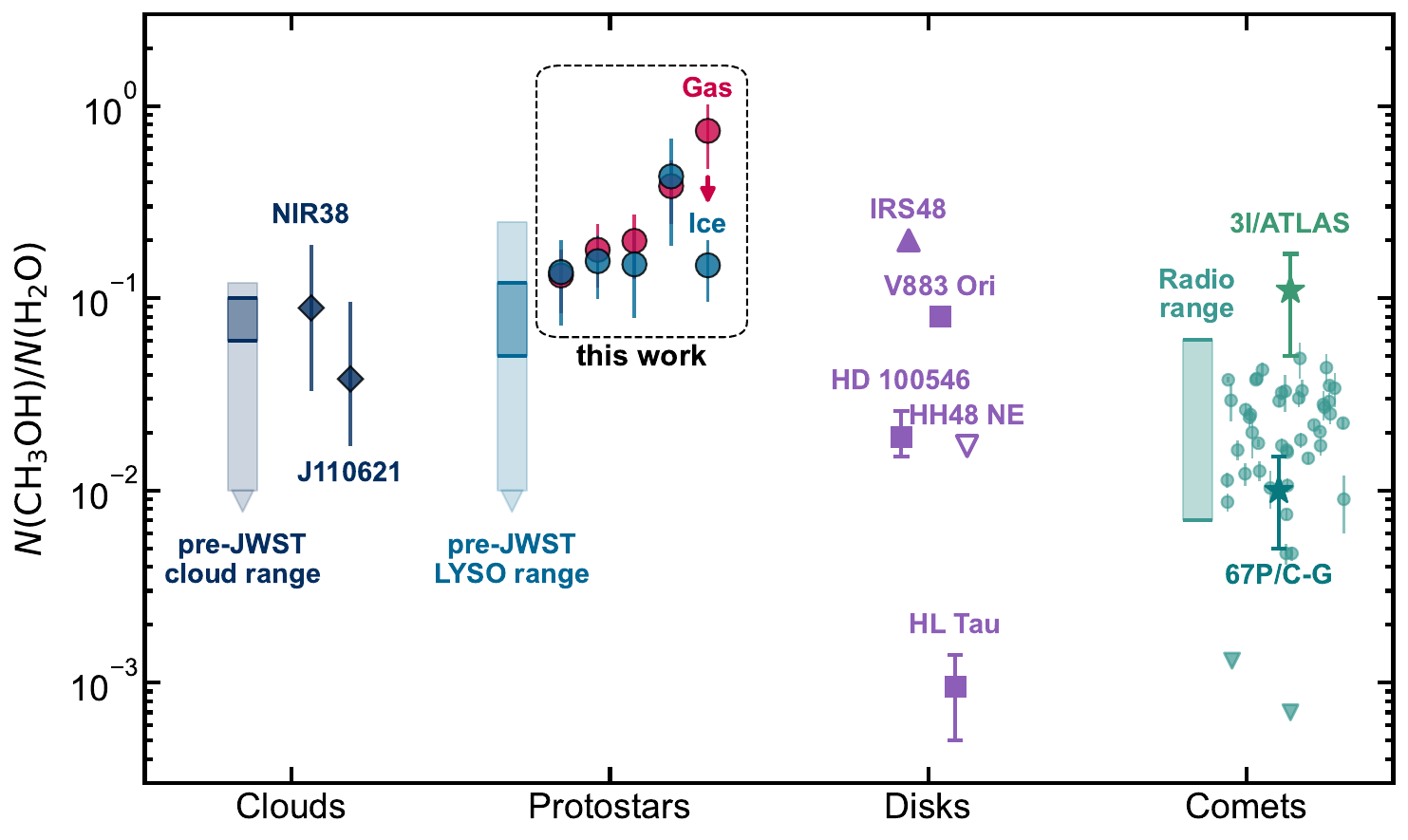}
\caption{Methanol abundances w.r.t. water across different stages of star and planet formation. The red arrow points from the gas value for B1-c, which is likely artificially enhanced (see text). The range of ice abundances measured toward background stars and LYSOs prior to JWST is also shown \citep{Boogert2015}, where darker blue denotes the detection quantile values with the full range in lighter blue. JWST measurements towards background stars are from \cite{McClure2023}. Protoplanetary disk values with filled and open markers represent gas and ice, respectively \citep{Tobin2023, Jeong2025, Soave2026, Sturm2024, Rampinelli2026}. Cometary abundances include the full range in Solar System comets obtained from radio observations, individual measurements from infrared observations, the abundance measured in-situ by the Rosetta mission toward comet 67P, and the overall value inferred from both radio and infrared data of the interstellar comet 3I/ATLAS \citep{Biver2024, Salazar-Manzano2026, Roth2026_ALMA, Roth2026_JWST, Biver2026}. Downward- and upward-pointing triangles denote upper and lower limits, respectively.}
\label{fig:prot_disks_comets}
\end{figure*}

From the observations presented here, we find that methanol supplied to the disk-feeding region largely survived transport through the protostellar envelope. The abundance ultimately incorporated into planets and planetesimals will nevertheless depend on subsequent disk evolution. By establishing this empirical upstream boundary condition, our measurements constrain the methanol inventory initially available to rapidly forming planetesimals \citep{Johansen2014} and provide a benchmark for evaluating subsequent methanol processing within the disk. Figure~\ref{fig:prot_disks_comets} compares the \ce{CH3OH}/\ce{H2O} ratios measured here toward solar-type protostars with existing measurements in protostellar ices, protoplanetary disks, and comets.

Methanol survival is especially consequential because it is a major component of protostellar ices. Pre-JWST methanol ice measurements toward low-mass young stellar objects (LYSOs) generally cluster around $\sim5$--$12\%$ with respect to water, slightly below but overlapping the range measured here, although the full distribution extends from upper limits of $1\%$ to detections at $\sim25\%$ \citep{Boogert2015}. Together with our JWST measurements, which reach $\sim30\%$, these observations show that methanol ices are typically abundant toward low-mass protostars. Methanol largely surviving through collapse means that this protostellar distribution should approximate the initial range of methanol abundances delivered to planet-forming disks, including our own protosolar disk.

The disk and cometary measurements span a broader range and are generally lower than the protostellar values, by factors ranging from a few to more than three orders of magnitude below the protostellar median. Among the disks, the outbursting  V883~Ori remains comparable to the protostellar values, at $\sim8\%$ \citep{Tobin2023, Jeong2025}, whereas the ice upper limit of $1.7\%$ toward HH48~NE \citep{Sturm2024} suggests that methanol may have been depleted during disk evolution. Similarly, a recent JWST survey of five edge-on disks found no clear \ce{CH3OH} ice absorption toward their sources \citep{Bergner2026}. The low gas-phase ratio reported for HL~Tau may indicate a similar process, although its interpretation remains uncertain because the disk’s high dust optical depth obscures the compact warm region and because much of its molecular reservoir remains frozen \citep{Soave2026}. Among Herbig Ae/Be disks, thermally desorbed gas in HD~100546 yields a ratio of ${\sim}2\%$, consistent with partial methanol depletion, whereas the non-detection of water toward the IRS~48 dust trap implies a ratio of ${\gtrsim}20\%$, possibly reflecting ice chemistry driven by efficient vertical mixing \citep{Rampinelli2026}.

Furthermore, the cometary measurements reveal substantial variation in the methanol inventories incorporated into planetesimals. An unusually methanol-poor protosolar nebula could explain the lower ratios in Solar System comets relative to the interstellar comet 3I/ATLAS. Still, a uniformly low inherited abundance cannot account for the diversity among comets formed within the same planetary system. A similar diversity is seen in methanol D/H ratios. In comet 67P, the ratio agrees with protostellar values, pointing to a prestellar origin \citep{Drozdovskaya2021}, whereas the lower deuteration in other comets and in the V883 Ori disk may indicate partial destruction and reformation \citep{Taquet2019, Yamato2024}.

Our measurements help constrain the evolutionary origin of this diversity. The pattern of methanol survival identified here favors chemical processing and redistribution within disks as major contributors to the range of methanol abundances observed in disks and comets, as opposed to substantial methanol alteration during the embedded protostellar phase. Possible mechanisms that could reconcile the observations toward protostars, disks, and comets include differential irradiation-driven processing of methanol and water in disk surface layers, followed by vertical turbulent mixing and radial drift that transport processed material toward the midplane, where comets form \citep[e.g.,][]{Ciesla2012,Bergner2021,Oberg2023}. Methanol-rich material may therefore represent a common starting point for planet-forming disks, with subsequent disk evolution potentially modifying the organic reservoir ultimately incorporated into planetesimals.

\section{Conclusions}

We combine ALMA and JWST observations of five low-mass protostars to perform the first source-by-source comparison of \ce{CH3OH}/\ce{H2O} abundance ratios in cold, envelope ices and warm, inner-envelope gas feeding the disk. The ice- and gas-phase ratios agree within their uncertainties for four out of five sources: IRAS2A, BHR71-IRS1, L483, and HOPS108. In the remaining source, B1-c, the elevated gas-phase ratio can be largely explained by preferential dust attenuation of the compact \ce{H2O}-emitting region.

These results provide empirical evidence that methanol largely survives transport from prestellar ices through the embedded protostellar phase into the disk-feeding region. Given the widespread detection of abundant methanol ice toward low-mass protostars, this means that substantial volatile-organic reservoirs may be a common initial condition for planetary systems. The diversity observed in disks and comets may then arise from subsequent chemical processing and redistribution occuring primarily during disk evolution.

\begin{acknowledgments}
We thank the PIs who lead the programs responsible for part of the data used in this work: Jes J\o rgensen, Merel van 't Hoff, Daniel Harsono, Audrey Countens, Michael Ressler, and Tom Megeath. We also thank Himanshu Tyagi for reducing the JWST data for HOPS108 and Neil Dello Russo for providing a compilation of infrared measurements of methanol abundances in comets. J.C.S. was supported by the Heising-Simons Foundation through a 51 Pegasi b Fellowship. K.S. gratefully acknowledges support from the Stanback Postdoctoral Fellowship in Comparative Planetary Evolution via the 3CPE at Caltech. Astrochemistry at Leiden is supported by funding from the European Research Council
(ERC) under the European Union’s Horizon 2020 research and innovation program (grant agreement No. 101019751 MOLDISK), the Netherlands Research School for Astronomy (NOVA), and the Danish National Research Foundation through the Center of Excellence “InterCat” (grant agreement No. DNRF150). This paper makes use of the following ALMA data: 2017.1.00693.S, 2019.1.00171.S, 2021.1.00319.S, 2023.1.01393.S. ALMA is a partnership of ESO (representing its member states), NSF (USA) and NINS (Japan), together with NRC (Canada), NSTC and ASIAA (Taiwan), and KASI (Republic of Korea), in cooperation with the Republic of Chile. The Joint ALMA Observatory is operated by ESO, AUI/NRAO and NAOJ. The National Radio Astronomy Observatory and Green Bank Observatory are facilities of the U.S. National Science Foundation operated under cooperative agreement by Associated Universities, Inc. CASSIS has been developed by IRAP-UPS/CNRS. This work is based on observations made with the NASA/ESA/CSA James Webb Space Telescope. The data were obtained from the Mikulski Archive for Space Telescopes at the Space Telescope Science Institute, which is operated by the Association of Universities for Research in Astronomy, Inc., under NASA contract NAS 5-03127 for JWST. These observations are associated with programs 1236, 1290, 2151, 5804, and 6161.
\end{acknowledgments}

\begin{contribution}
J.C.S. conceived and designed the study, analyzed the ALMA data, developed the models, interpreted the results, and wrote the original manuscript. K.S. contributed to the JWST observing programs, derived the ice column densities, contributed to the interpretation of the results, and wrote, reviewed and edited the manuscript. K.I.\"O., E.F.v.D., and Y.-L.Y. contributed to the JWST observing programs, interpretation of the results, and review and editing of the manuscript. \L.T. contributed to the JWST observing programs and data reduction, and review and editing of the manuscript. All authors approved the final manuscript. Anthropic’s Claude (Sonnet 4.5) was used to assist in developing the plotting and analysis code presented in this work.

\end{contribution}

%
\facilities{ALMA, JWST}

\software{\texttt{Cassis} \citep{Vastel2015}, \texttt{Matplotlib} \citep{Hunter2007}, \texttt{NumPy} \citep{vanderWalt2011}, \texttt{Scipy} \citep{Virtanen2020}.}


\appendix

\section{Source properties and observational parameters}
\label{app:source}
The sources' physical properties as well as the observational parameters of both the ALMA and JWST data are listed in Table \ref{tab:source_params}.

\begin{table*}[htb!]
\centering
\caption{Observational parameters and physical properties of the sources.}
\begin{threeparttable}
\begin{tabular*}{\textwidth}{llcccccc}
\hline
Source                  & R.A.; Dec. (J2000)\tnote{a}           & ALMA beamsize         & Observing Program         & $d$                   & $L_\mathrm{bol}$      & $M_\mathrm{env}$      & Ref.\tnote{d}\\
                        & (hh:mm:ss.s); (dd:mm:ss.s)            & ($^{\prime\prime}$)   & (ALMA; JWST)& (pc)                  & (L$_\odot$)           & (M$_\odot$)           &              \\
\hline
\multirow{2}{*}{HOPS108}    & 05:35:27.084; -05:10:00.07   & $0.40\times0.33$      & 2023.1.01393.S     & \multirow{2}{*}{420}  & \multirow{2}{*}{7.0}  & \multirow{2}{*}{0.8}  & 1--6\\
                            & 05:35:27.08; -05:10:00.07   &                       & 5804              &       &                   &                   &\\
\hline
\multirow{2}{*}{IRAS2A}     & 03:28:55.571; +31:14:36.90   & $0.46\times0.19$      & 2021.1.00319.S     & \multirow{2}{*}{320}  & \multirow{2}{*}{68\tnote{b}}& \multirow{2}{*}{4.6\tnote{c}}      & \multirow{2}{*}{7--11}\\
                            & 03:28:55.57; +31:14:36.90(.97)   &                       & 1236, 1960         &       &                   &                   &\\
\hline
\multirow{2}{*}{B1-c}       & 03:33:17.887; +31:09:31.71   & $0.87\times0.53$      & 2019.1.00171.S     & \multirow{2}{*}{320}  & \multirow{2}{*}{5.9\tnote{b}}& \multirow{2}{*}{6.3\tnote{c}}      & \multirow{2}{*}{10--14}\\
                            & 03:33:17.90; +31:09:31.86   &                       & 1290              &       &                   &                   &\\
\hline
\multirow{2}{*}{BHR71-IRS1} & 12:01:36.483; -65:08:49.30   & $0.75\times0.56$      & 2017.1.00693.S     & \multirow{2}{*}{200}   & \multirow{2}{*}{15}  & \multirow{2}{*}{2.7}   & \multirow{2}{*}{15--18}\\
                            & 12:01:36.44(.47); -65:08:49.57(.36)     &                       & 1290, 6161         &       &                   &                   &\\
\hline
\multirow{2}{*}{L483}       & 18:17:29.937; -04:39:39.60   & $0.86\times0.54$      & 2017.1.00693.S     & \multirow{2}{*}{200}   & \multirow{2}{*}{10}  & \multirow{2}{*}{4.4}   & \multirow{2}{*}{19--22}\\
                            & 18:17:29.97(.98); -04:39:39.90(.92)     &                       & 2151, 6161         &       &                   &                   &\\
\hline
\end{tabular*}

\begin{tablenotes}
\footnotesize
\item[a] Coordinates for the pixel (ALMA; top) and the center of the aperture (JWST; bottom) from which spectra were extracted. Where applicable, JWST values show the extraction position for NIRSpec first with slight MIRI differences in parenthesis.
\item[b] From ref.~9, rescaled for $d=320$ pc.
\item[c] From ref.~12, rescaled for $d=320$ pc.
\item[d] References:
1: \citep{Menten2007};
2: \citep{Kim2008};
3: \citep{Kounkel2017};
4: \citep{Chahine2022};
5: \citep{Osorio2017};
6: \citep{Furlan2016};
7: \citep{Cernis1990};
8: \citep{Imai2018};
9: \citep{Jorgensen2004};
10: \citep{Karska2018};
11: \citep{Enoch2009};
12: \citep{Ortiz-Leon2018}; 
13: \citep{Stephens2019}; 
14: \citep{Tobin2016};
15: \citep{Straizys1994}; 
16: \citep{Bourke1997}; 
17: \citep{Kristensen2012}
18: \citep{Tobin2019}; 
19: \citep{Jacobsen2019}; 
20: \citep{Hirota2009}; 
21: \citep{Tafalla2000}; 
22: \citep{Jorgensen2004_L483}.
\end{tablenotes}
\end{threeparttable}
\label{tab:source_params}
\end{table*}
\section{Gas-phase observations}
\label{app:gas_obs}
\subsection{Line fits}
\begin{figure}[htb!]
\centering
\includegraphics[width=\textwidth]{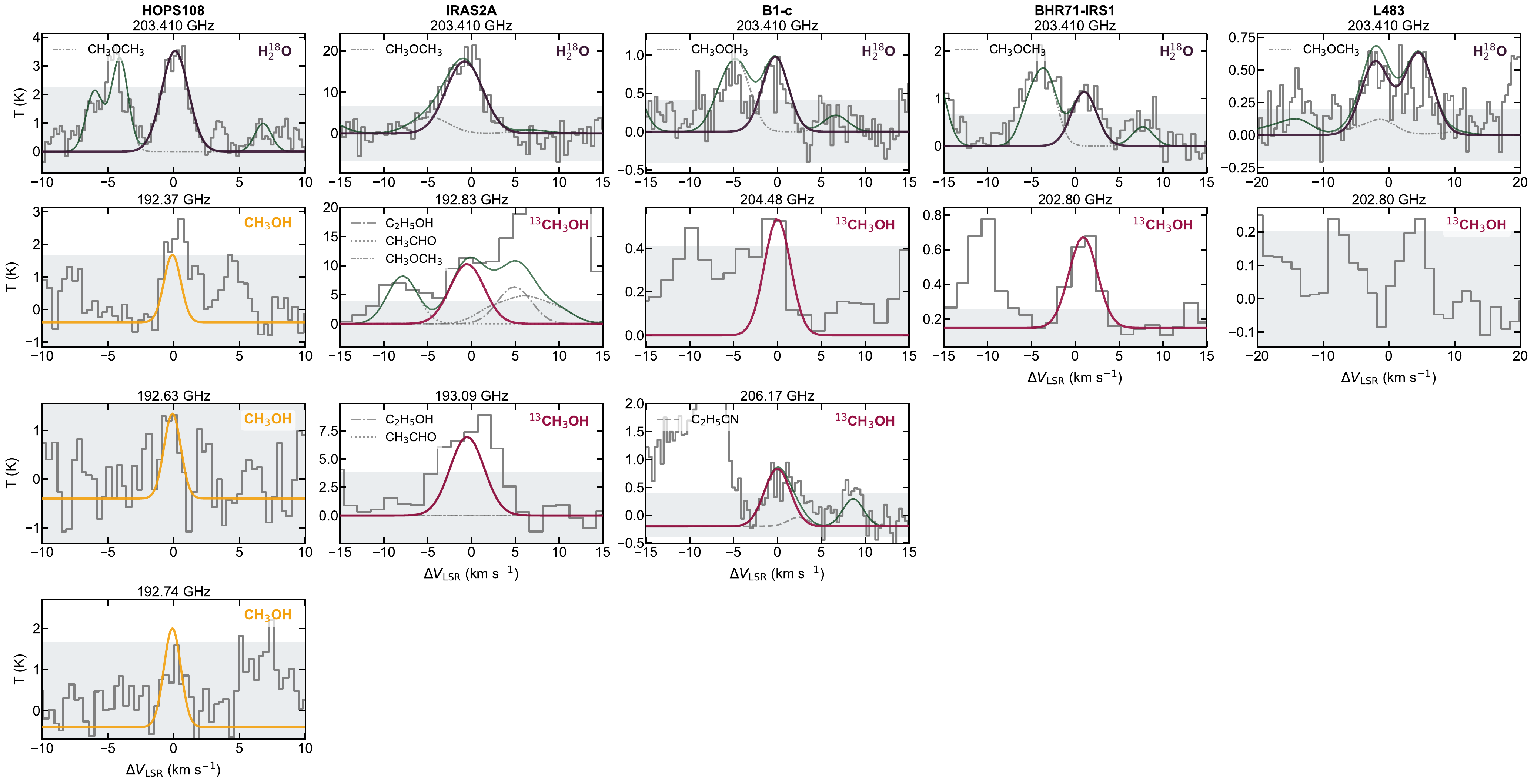}
\caption{Observed spectra centered on the main water and methanol lines, overlaid with the best-fit LTE models. Where relevant, blended species are shown as gray lines and the combined model as a solid green line. The gray shaded area marks the 3$\sigma$ threshold. The underfitting in the \ce{CH3OH} line at $\sim$192.37 GHz toward HOPS108 is attributed to small ($\leq25$ K) variations in $T_{\rm{ex}}$.}
\label{fig:lines_alma}
\end{figure}

Table~\ref{tab:transitions} summarizes the targeted water and methanol transitions and their spectroscopic properties. Table~\ref{tab:fit_gas} lists the column densities ($N$), systemic velocities ($V_{\rm LSR}$), and full widths at half maximum (FWHM) obtained from the best-fit models to the observed spectra, and the resulting fits are shown in Figure \ref{fig:lines_alma}. The fits assume beam-filling emission. Spectroscopic parameters were taken from the Cologne Database for Molecular Spectroscopy \citep[CDMS;][]{Muller2001,Muller2005} and the Jet Propulsion Laboratory catalog \citep[JPL;][]{pic1998}, primarily based on the laboratory measurements of \citep[][H$_2^{18}$O]{deLucia1972}, \citep[][\ce{^{13}CH3OH}]{Xu1997}, \citep[][CH$_3^{18}$OH]{Fisher2007}, and \citep[][\ce{CH3OH}]{Xu2008}. For L483, the \ce{H2^{18}O} emission is best fit with two velocity components, consistent with previous analyses of the same dataset \citep{Jensen2019}.

\begin{table}[htb!]
    \centering
    \caption{Main transitions covered in the gas-phase observations.}
    \begin{tabular}{ccccc}
    \hline
    Species         &   Transition              &   Frequency (MHz)     &   $E_\mathrm{up}$ (K) &   $A_\mathrm{ij}$ (s$^{-1}$)\\
    \hline
    \multicolumn{5}{c}{All programs}\\
    H$_2$$^{18}$O   & $3_{1,3}-2_{2,0}$         & 203407.520 & 203.68 & $4.81\times10^{-06}$ \\
    \hline
    \multicolumn{5}{c}{2017.1.00693.S}\\
    \ce{^{13}CH3OH} & $6_{3,3}-7_{2,5}$         & 202797.768 &  95.53 & $1.04\times10^{-05}$ \\
    \hline
    \multicolumn{5}{c}{2019.1.00171.S}\\
    \ce{^{13}CH3OH} & $16_{4,12,0}-17_{3,14,0}$ & 204477.981 & 404.36 & $1.52\times10^{-05}$ \\
    \ce{^{13}CH3OH} & $19_{1,18,0}-19_{0,19,0}$ & 206170.671 & 451.36 & $3.06\times10^{-05}$ \\
    \hline
    \multicolumn{5}{c}{2021.1.00319.S}\\
    \ce{^{13}CH3OH} & $5_{2,4,0}-6_{1,5,0}$     & 192825.762 &  71.78 & $1.19\times10^{-05}$ \\
    \ce{^{13}CH3OH} & $17_{1,16,0}-17_{0,17,0}$ & 193085.861 & 367.60 & $2.73\times10^{-05}$ \\
    \hline
    \multicolumn{5}{c}{2023.1.01393.S}\\
    CH$_3$$^{18}$OH      & $18_{3,16,0}-17_{4,13,0}$   & 192380.077 & 430.37 & $1.20\times10^{-05}$ \\
    CH$_3$$^{18}$OH      & $11_{5,6,1}-12_{4,9,1}$     & 204108.169 & 271.71 & $9.67\times10^{-06}$ \\
    CH$_3$$^{18}$OH      & $16_{3,14,1}-15_{4,12,1}$   & 204333.482 & 365.09 & $1.36\times10^{-05}$ \\
    \ce{CH3OH}           & $4_{1,4,6}-3_{1,3,6}$       & 192370.499 & 705.87 & $2.78\times10^{-05}$ \\
    \ce{CH3OH}           & $23_{6,17,2}-24_{5,20,2}$   & 192626.330 & 824.84 & $1.21\times10^{-05}$ \\
    \ce{CH3OH}           & $4_{3,1,6}-3_{3,0,6}$       & 192739.467 & 681.22 & $1.32\times10^{-05}$ \\
    \hline
    \end{tabular}
    \label{tab:transitions}
\end{table}

\begin{table}[htb!]
\centering
\caption{Best-fit LTE model parameters (ALMA observations).}
\begin{threeparttable}
\begin{tabular}{llccc}
\toprule
& & $N$ & FWHM & $V_{\rm LSR}$ \\
Source & Species & (molec.\ cm$^{-2}$) & (km s$^{-1}$) & (km s$^{-1}$) \\
\midrule
HOPS108 & H$_2^{18}$O & $(5.50\pm1.42)\times10^{15}$ & $2.40\pm0.72$ & 12.4 \\
 & CH$_3^{18}$OH & $<1.00\times10^{16}$ & $2.40\pm0.72$ & 12.4 \\
 & CH$_3$OH & $(5.00\pm1.29)\times10^{17}$ & $1.50\pm0.45$ & 12.2 \\
\midrule
IRAS2A & H$_2^{18}$O & $(5.80\pm1.50)\times10^{16}$ & $4.80\pm1.44$ & 6.7 \\
 & $^{13}$CH$_3$OH & $(9.00\pm2.33)\times10^{16}$ & $4.50\pm1.35$ & 7.0 \\
\midrule
B1-c & H$_2^{18}$O & $(2.20\pm0.57)\times10^{15}$ & $3.20\pm0.96$ & 6.1 \\
 & $^{13}$CH$_3$OH & $(1.80\pm0.47)\times10^{16}$ & $3.50\pm1.05$ & 6.3 \\
\midrule
BHR71-IRS1 & H$_2^{18}$O & $(2.50\pm0.65)\times10^{15}$ & $3.40\pm1.02$ & -4.0 \\
 & $^{13}$CH$_3$OH & $(4.80\pm1.24)\times10^{15}$ & $3.80\pm1.14$ & -4.1 \\
\midrule
L483 & H$_2^{18}$O (comp.\ 1) & $(1.80\pm0.47)\times10^{15}$ & $5.00\pm1.50$ & 2.4 \\
 & H$_2^{18}$O (comp.\ 2) & $(2.10\pm0.54)\times10^{15}$ & $5.20\pm1.56$ & 9.0 \\
 & $^{13}$CH$_3$OH \tnote{a} & $1.50\times10^{16}$ & -- & -- \\
\bottomrule
\end{tabular}
\begin{tablenotes}
\footnotesize
\item[a] $N$(\ce{^{13}CH3OH}) derived from \citep{Jacobsen2019} assuming beam-filling emission and a beam size of $\sim1^{\prime\prime}$.
\end{tablenotes}
\end{threeparttable}
\label{tab:fit_gas}
\end{table}

The only transitions for which blended species could not be confidently identified are the \ce{^{13}CH3OH} line at 204.48 GHz toward B1-c and the \ce{^{13}CH3OH} line at 193.09 GHz toward IRAS2A. The former is plausibly blended with glycolonitrile (\ce{HOCH2CN}) and acetone (\ce{CH3COCH3}), whereas the latter is plausibly blended with vinyl cyanide (\ce{^{13}CH2CHCN}) and ethyl cyanide (\ce{CH3^{13}CH2CN}). These candidate contaminants cannot be confirmed with the available spectral coverage; however, adopting their upper limits changes the derived \ce{^{13}CH3OH} column densities by less than their corresponding uncertainties. 

\subsection{Optical-depth assessment}

Methanol and its minor isotopologue \ce{^{13}CH3OH} may be affected by line opacity. We therefore estimate the optical depths of the \ce{CH3OH} transitions toward HOPS108 and the \ce{^{13}CH3OH} transitions toward the remaining sources. Because beam dilution affects the inferred intrinsic brightness temperature, we consider the limiting case in which the \ce{CH3OH} emission originates within the estimated \ce{H2O} sublimation radius (see the subsection on spatial scale correction for the determination of these radii). For each transition, we derive the optical depth by matching the observed continuum-subtracted peak brightness temperature using
\begin{equation}
T_{\rm mb}=\eta_{\rm bf}
\left[J_\nu(T_{\rm ex})-J_\nu(T_{\rm bg})\right]
\left(1-e^{-\tau}\right),
\end{equation}

\noindent where $T_{\rm mb}$ is the observed continuum-subtracted main-beam brightness temperature, $\eta_{\rm bf}$ is the Gaussian beam-dilution factor, $J_\nu(T)$ is the Planck brightness temperature, $T_{\rm bg}=2.725$~K is the cosmic microwave background temperature, $T_{\rm ex}=124$~K is the adopted excitation temperature, and $\tau$ is the optical depth.

Under these assumptions, all analyzed \ce{CH3OH} and \ce{^{13}CH3OH} transitions have $\tau\lesssim0.1$ and are therefore consistent with optically thin emission. Including the measured local continuum brightness in the background term does not affect the $\tau$ estimations. Furthermore, the inferred optical depths remain low when the excitation temperature is varied from 100 to 250~K, with $\tau\lesssim0.3$ in all cases.

\section{Ice-phase observations}
\label{app:ice_obs}

\subsection{Spectral extraction and astrometry}
Spectral extraction positions IRwere determined independently for the MIRI and NIRSpec data, so small offsets relative to the ALMA positions may arise from calibration uncertainties between instruments alongisde genuine wavelength-dependent source structure (Table \ref{tab:source_params}). Because MIRI and NIRSpec may also exhibit relative offsets, we centered each extraction independently on the brightest pixel at approximately 5~$\mu$m in the corresponding data cube, in order to extract emission from the same physical position. The data products used in this study are available at \url{https://doi.org/10.17909/ven6-at05}

\subsection{Continua and silicate features}
\begin{figure}[htb!]
\centering
\includegraphics[width=\textwidth]{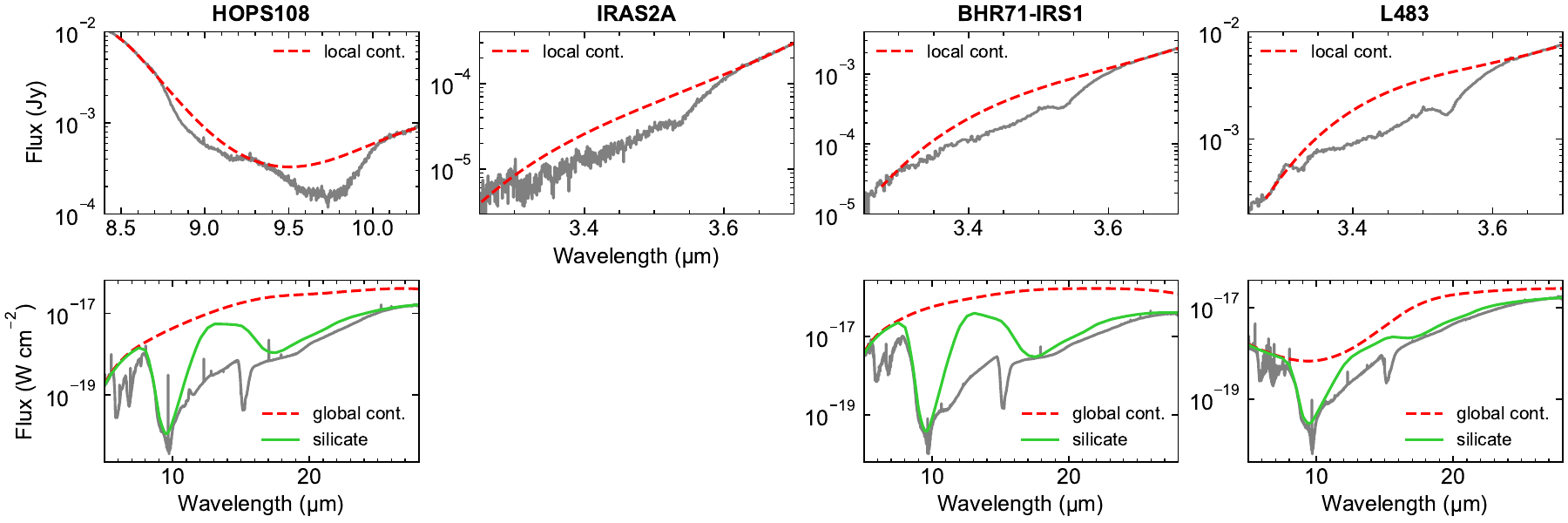}
\caption{Continuum and silicate models used to isolate the \ce{CH3OH} and \ce{H2O} ice absorption features toward HOPS108, IRAS2A, BHR71-IRS1, and L483. The red dashed curves show the adopted continuum fits: local polynomial continua for the \ce{CH3OH} bands and global spline continua for the \ce{H2O} libration band. The solid green curves show the silicate fits constructed from a combination of olivine and pyroxene.}
\label{fig:ice_continua}
\end{figure}

The continuum fits and silicate models used to extract the \ce{CH3OH} and \ce{H2O} ice absorption features are shown in Figure~\ref{fig:ice_continua}. B1-c is not shown because its methanol and water column densities were adopted from \citep{Chen2024}. Likewise, the water column density in IRAS2A was adopted from \citep{Rocha2024}.

\subsection{Ice fits and column densities}
\begin{figure}[htb!]
\centering
\includegraphics[width=\textwidth]{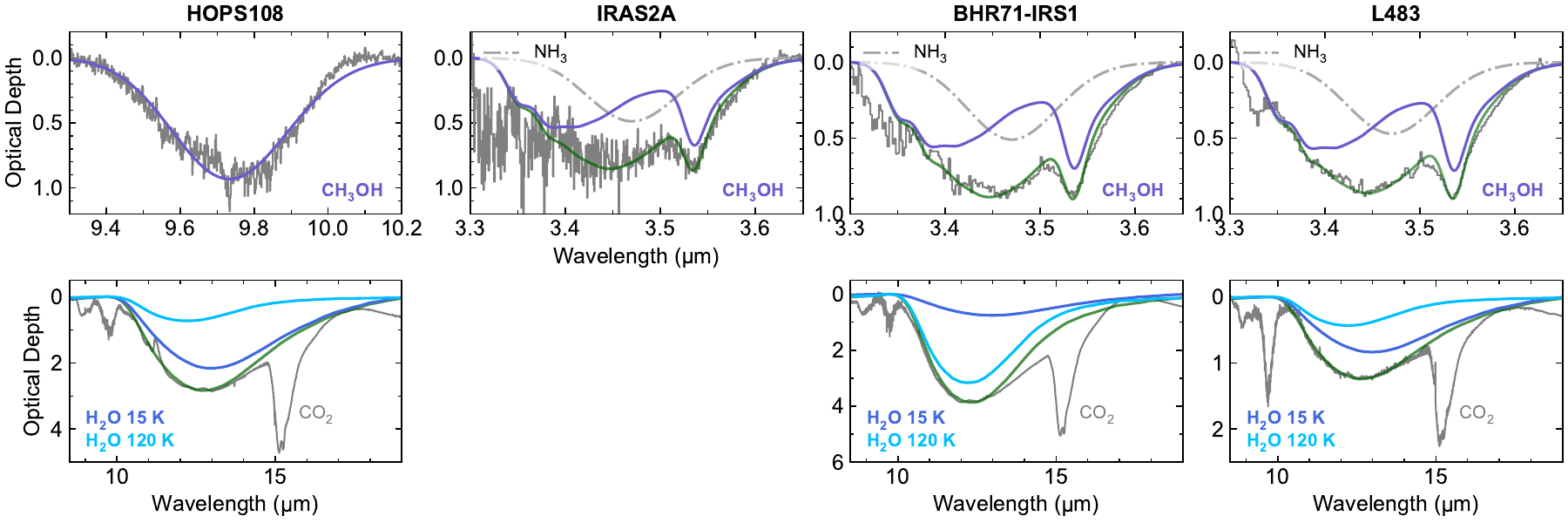}
\caption{Observed IR spectra of the water and methanol lines used to derive the column densities used in this study, overlaid with fits of laboratory data and Gaussian models. Where relevant, blended species are shown as gray lines and the combined model as a solid green line.}
\label{fig:peaks_jwst}
\end{figure}

The fits used to derive the ice column densities measured in this work are shown in Figure~\ref{fig:peaks_jwst}. Table~\ref{tab:N_ice} summarizes the water and methanol ice column densities adopted for the full sample, including both the values derived here and those taken from the literature.

\begin{table}[htb!]
\centering
\caption{Ice column densities (JWST observations).}
\begin{threeparttable}
\begin{tabular}{lcc}
\toprule
Source      & $N$(\ce{H2O})                         & $N$(\ce{CH3OH})\\
            & (molec. cm$^{-2}$)                    & (molec. cm$^{-2}$)\\
\midrule
HOPS108     & $(2.2\pm0.6)\times10^{19}$            & $(2.4\pm0.9)\times10^{18}$\\
IRAS2A      & $(3.0\pm0.1)\times10^{19}$ \tnote{a}  & $(3.0\pm1.1)\times10^{18}$\\
B1-c        & $(2.5\pm0.2)\times10^{19}$ \tnote{b}  & $(2.9\pm1.0)\times10^{18}$ \tnote{c}\\
BHR71-IRS1  & $(2.8\pm0.7)\times10^{19}$            & $(3.1\pm1.2)\times10^{18}$\\
L483        & $(9.7\pm4.9)\times10^{18}$            & $(3.2\pm0.8)\times10^{18}$\\
\bottomrule
\end{tabular}
\begin{tablenotes}
\footnotesize
\item[a] From \citep{Rocha2024}.
\item[b] From \citep{Chen2024}.
\item[b] From \citep{Chen2024} corrected for band strength from \citep{Hudson2024}.
\end{tablenotes}
\end{threeparttable}
\label{tab:N_ice}
\end{table}

\section{Spatial scale correction}
\label{app:spatial_corr}

We apply corrections for the different spatial scales probed by JWST and ALMA to improve the direct comparison between the ice- and gas-phase column-density ratios. Both corrections are based on physically motivated models of the protostellar envelope that account for the spatial distributions of the gas and ice.

Regarding ALMA, the hot-core emission observed in this work are either unresolved or only marginally resolved, and may therefore be affected by beam dilution. The magnitude of this effect depends on the angular size of the emitting region, which is determined by the molecular sublimation radius together with the source luminosity and distance. Thus, molecules with different sublimation temperatures may have different emitting areas within the same source, which can bias unresolved column-density ratios \citep{Nazari2022_nbearing}. To account for these effects, we estimate their emitting sizes using a simple toy model of a spherically symmetric, optically thin infalling envelope with a power-law temperature profile,

\begin{equation}
T(r) = T_0 \left(\frac{r}{r_0}\right)^{-\beta},
\label{eq:T_power}
\end{equation}

\noindent where $T_0$ is the temperature at a reference radius $r_0$, and $\beta$ is given by \citep{Adams1985}:

\begin{equation}
\beta = \frac{2}{4 + n}.
\end{equation}

Here, $n$ is the spectral index of the dust absorption opacity, defined by $\kappa_\nu \propto \nu^n$. Recent observations of ten Class~0 protostars yield mean and median dust-opacity spectral indices of $n \sim 1.5$ \citep{Cacciapuoti2025}, corresponding to $\beta \approx 2/5.5$. Equation~\ref{eq:T_power} implies that the ratio of the sublimation radii, $r_{\mathrm{subl}}$, of species $i$ and $j$ is determined by their sublimation temperatures, $T_{\mathrm{subl}}$:

\begin{equation}
\frac{r_{\mathrm{subl}}^i}{r_{\mathrm{subl}}^j}
=
\left(
\frac{T_{\mathrm{subl}}^i}{T_{\mathrm{subl}}^j}
\right)^{-1/\beta}.
\label{eq:r_ratio}
\end{equation}

To determine the absolute sublimation radius of each molecule, we anchor the temperature profile using the empirical relation for the 100 K radius for embedded protostars \citep{Bisschop2007,vantHoff2022}:

\begin{equation}
r_{T=100\mathrm{K}} = 15.4 \sqrt{\frac{L}{L_\odot}},
\label{eq:lum_anchor}
\end{equation}

\noindent where $L$ is the bolometric luminosity of the source. This relation was originally derived from one-dimensional radiative-transfer models of spherically symmetric, free-falling envelopes around high-mass protostars \citep{Bisschop2007} and was subsequently shown to describe low-mass protostellar envelopes under similar assumptions \citep{vantHoff2022}. 

We combine Equations~\ref{eq:r_ratio} and \ref{eq:lum_anchor} to calculate the sublimation radius of each molecule and convert it to an angular source size using $\theta_{\mathrm{subl}} \approx 2r_{\mathrm{subl}}/d$, where $d$ is the source distance. Assuming that both the synthesized beam and the emitting region can be approximated as Gaussian, the observed beam-averaged column density of species (i) is reduced by the beam-dilution factor

\begin{equation}
f_i=\frac{\theta_b^2+\theta_i^2}
{\theta_i^2},
\end{equation}

\noindent where ($\theta_b$) is the geometric-mean FWHM of the synthesized beam and ($\theta_i$) is the angular diameter of the emitting region estimated from the sublimation radius. The observed molecular column-density ratios are then corrected according to

\begin{equation}
\left(\frac{N_i}{N_j}\right)_{\rm int}=
\left(\frac{N_i}{N_j}\right)_{\rm obs}
\frac{f_i}{f_j}.
\end{equation}

Because the emitting sizes depend on both the molecular sublimation temperatures and the source luminosity, and the beam dilution also depends on the synthesized beam size and source distance, the resulting correction factor is evaluated separately for each source. To estimate the sublimation temperatures under protostellar-envelope conditions, we perform first-order desorption simulations assuming a constant heating rate using the Polanyi-Wigner equation:

\begin{equation}
-\frac{dN}{dT} =\frac{\nu}{\beta_h}N
\exp\left(-\frac{E_b}{T}\right),
\end{equation}

\noindent where $\nu$ is the pre-exponential factor, related to the vibrational frequency of the molecule in the adsorbate-surface potential well; $E_b$ is the binding energy; and $\beta_h$ is the heating rate. The equation was integrated numerically and the desorption rate was evaluated at each temperature to determine the desorption profile. The sublimation temperature, $T_{\mathrm{subl}}$, is taken to be the peak of the simulated desorption curve, which differs by $\lesssim3\%$ from the temperatures at which 50\% and 99\% of the ice has sublimated. We adopt the intermediate heating rate of 1 K per 1000 yr from the medium warm-up model of an infalling protostellar envelope presented by Garrod et al. \citep{Garrod2006_MF,Garrod2022}. Varying the heating rate between the fast ($\sim$1 K per 250 yr) and slow ($\sim$1 K per 5000 yr) warm-up scenarios changes the desorption peak temperatures by less than 6\%. The desorption parameters are taken to be $\nu=4.96\times10^{15}$ s$^{-1}$ and $E_b=5707$ K for \ce{H2O} \citep{Minissale2022}, and $\nu=3.4\times10^{17}$ s$^{-1}$ and $E_b=5750$ K for \ce{CH3OH} \citep{Narayanan2025}. For methanol, we adopt the experimental values derived in the multilayer regime, where methanol interacts predominantly with other methanol molecules, because the corresponding parameters for the monolayer \ce{CH3OH}-\ce{H2O} case could not be determined experimentally \citep{Narayanan2025}. These values yield characteristic sublimation temperatures of 88.7 K for methanol and 93.9 K for water. The resulting diameters of the \ce{H2O} and \ce{CH3OH} sublimation regions are summarized in Table~\ref{tab:source_sizes}. These estimates are not intended to reproduce the detailed emission morphology of each source, which depends on unconstrained factors such as the envelope structure, the presence of a disk, and the radial distribution of the line emissivity (see below), but they provide a physically motivated estimate of how the different sublimation radii of the two species may affect the observed ratios. For unresolved emission, the beam-dilution correction depends only on the ratio of the two sizes, $(\theta_{\ce{H2O}}/\theta_{\ce{CH3OH}})^2 \sim 0.73$, whereas for resolved emission it approaches unity. Thus, the correction is bounded within this range for all sources, regardless of the absolute emitting sizes, and the effect is generally modest.

\begin{table}[htb!]
\centering
\caption{Estimated diameters of the \ce{H2O} and \ce{CH3OH} sublimation regions adopted for the beam-dilution corrections.}
\begin{tabular}{lcc}
\toprule
Source      & \ce{H2O}          & \ce{CH3OH} \\
            & $\arcsec$ (au)    & $\arcsec$ (au) \\
\midrule
HOPS108     & 0.23 (97)         & 0.27 (113)\\
IRAS2A      & 0.94 (301)        & 1.1 (352)\\
B1-c        & 0.28 (90)         & 0.32 (102)\\
BHR71-IRS1  & 0.71 (142)        & 0.83 (166)\\
L483        & 0.58 (116)        & 0.68 (136)\\
\bottomrule
\end{tabular}
\label{tab:source_sizes}
\end{table}

For JWST, differences in the spatial distributions of ice species can also bias the observed column-density ratios. Unlike ALMA, which probes only the compact warm inner envelope, JWST measures absorption integrated along the entire line of sight toward the protostar and therefore weights the contribution of each ice species by the radial extent of its reservoir within the envelope. Species with more extended ice reservoirs will consequently be overrepresented in the observed column-density ratios relative to species confined to smaller radii. We estimate this effect using the same spherically symmetric free-falling envelope model described above. The gas density is assumed to follow:

\begin{equation}
n(r)=n_0\left(\frac{r}{r_0}\right)^{-\alpha},
\label{eq:density}
\end{equation}

\noindent with $\alpha=3/2$ and $n_0=1.35\times10^4$ cm$^{-3}$ at $r_0=17,000$ au, following the fiducial power-law envelope model presented by Kristensen et al. and Chen et al. \citep{Kristensen2012, Chen2024}. For each species i, the ice is assumed to occupy a shell bounded internally by thermal desorption and externally by the minimum visual extinction required for ice formation. The inner radius, $r_{\mathrm{in}}$, is calculated separately for each source from Equations~\ref{eq:r_ratio} and \ref{eq:lum_anchor}, using the source bolometric luminosity and the sublimation temperatures derived above. The outer radius, $r_{\mathrm{out}}$, is determined by requiring that the hydrogen column from $r_{\mathrm{out}}$ to the envelope boundary ($R_\mathrm{env}=10^4$ au) equals $N_\mathrm{H}=2.21\times10^{21}$ $A_\mathrm{V}$ cm$^{-2}$ \citep{Guver2009}, adopting $A_\mathrm{V}$ (\ce{CH3OH})=9.0 mag and $A_\mathrm{V}$ (\ce{H2O})=1.6 mag \citep{Boogert2015}.

Assuming a uniform ice abundance within each shell, the observed column density of species i is proportional to the line-of-sight integral of Equation~\ref{eq:density},

\begin{equation}
\mathcal{I}_i\propto
\int_{r_{\mathrm{in},i}}^{r_{\mathrm{out},i}}
r^{-\alpha}\,dr,
\end{equation}

\noindent where $\mathcal{I}_i$ represents the contribution from the ice shell of species $i$ along the line of sight. We define the corresponding line-of-sight correction factor as

\begin{equation}
C_{\rm LOS}=\frac{\mathcal{I}_{\mathrm{H_2O}}}
{\mathcal{I}_{\mathrm{CH_3OH}}},
\end{equation}

\noindent which is applied to convert the observed \ce{CH3OH}/\ce{H2O} ice column-density ratio into the intrinsic abundance ratio. The correction factor is evaluated separately for each source, yielding $C_{\rm LOS}=1.29$ for HOPS108, 1.57 for IRAS2A, 1.35 for BHR71-IRS1, 1.32 for L483, and 1.28 for B1-c.

Both treatments necessarily rely on simplified representations of protostellar envelopes and ice distributions. For ALMA, methanol entrapment within (or co-desorption with) water-rich ice could complicate this treatment by introducing more than one desorption component \citep[e.g.,][]{Simon2023, Narayanan2025}. If it is mixed within the water ice, methanol may desorb partly near the temperature associated with its intrinsic binding energy, while a fraction may remain in the ice until the water matrix sublimates. However, most interstellar methanol is thought to form after heavy CO freeze-out, within a water-poor ice matrix that grows on top of the water-rich layer formed in earlier cloud stages \citep[e.g.,][]{Boogert2015, Oberg2021}. Extensive entrapment within water ice is therefore unlikely, although a limited fraction may become incorporated into the water-rich layer through diffusion, occupation of deep binding sites, or potential minor methanol formation during the earlier water-rich ice phase \citep[e.g.,][]{Qasim2018}. In either case, the \ce{H2O} and \ce{CH3OH} sublimation temperatures differ by only $\sim6$\%, making the resulting beam-dilution corrections only weakly sensitive to whether methanol desorbs independently or partly with the water matrix. A further limitation is that the toy model assumes a spherically symmetric envelope and neglects structural components such as an embedded disk, which can modify the temperature distribution in the inner envelope \citep[e.g.,][]{Nazari2022_disk}. 

Although the JWST correction accounts for source-to-source luminosity differences in the inner boundaries of the ice reservoirs, it does not capture variations in envelope density structure, outer radius, or geometry, and both the inner and outer boundaries remain uncertain. Methanol entrapment and/or co-desorption with water may broaden its inner desorption boundary, while its outer formation boundary may be affected by secondary formation pathways operating over different collapse timescales. Nevertheless, these models provide physically motivated first-order corrections that improve the comparison between the ice- and gas-phase \ce{CH3OH}/\ce{H2O} column-density ratios.

\section{Ice and gas ratios before and after correction}
\label{app:ratios_corr}

\begin{figure}[htb!]
\centering
\includegraphics[scale=0.4]{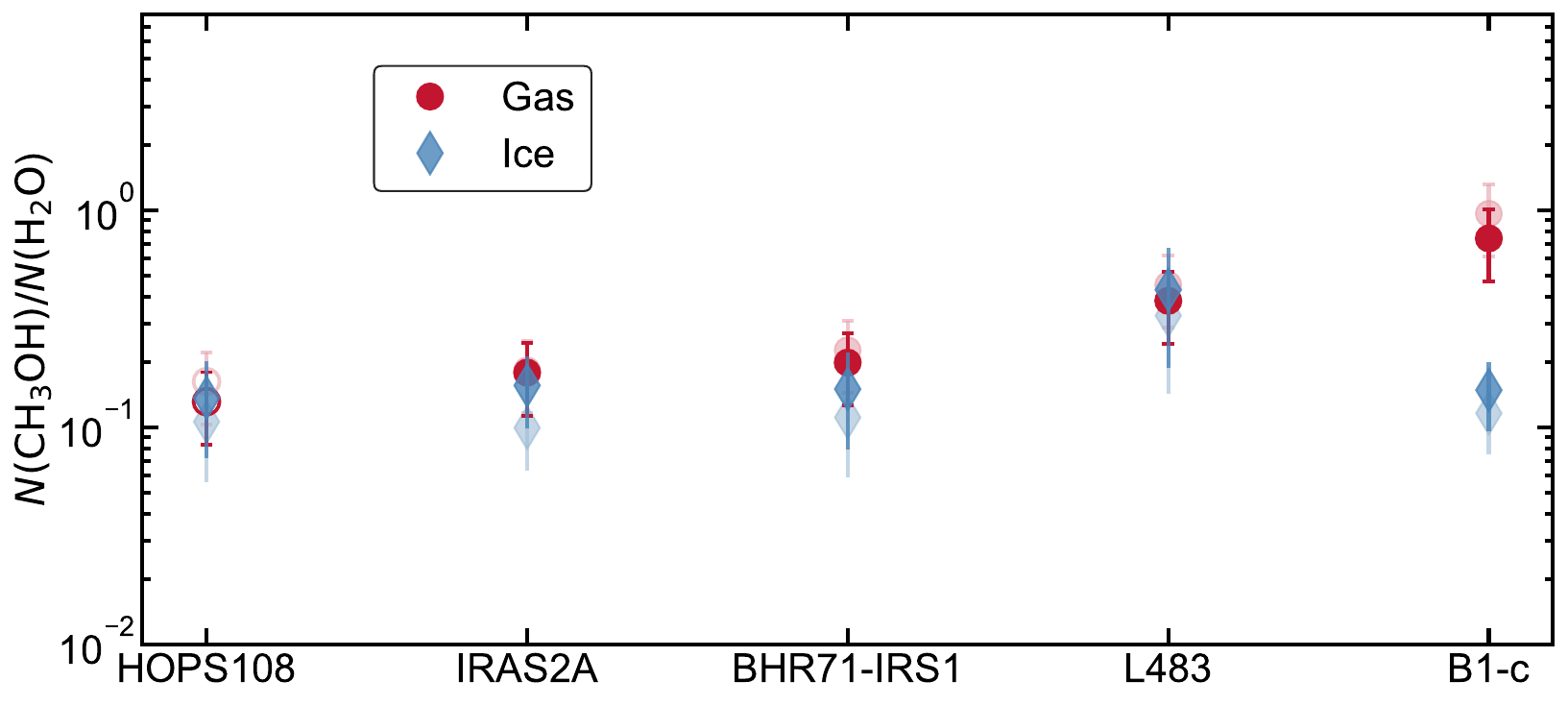}
\caption{Column density ratios $N$(\ce{CH3OH})/$N$(\ce{H2O}) measured in the gas phase (red circles) and in the ice (blue diamonds). Light-colored symbols represent the raw column density ratios, while dark symbols show the values corrected for the different spatial scales. HOPS108 is shown with a hollow marker because its gas-phase column density was derived from optically thin \ce{^{12}CH3OH}, while the other sources were derived from \ce{^{13}CH3OH}.}
\label{fig:raw_corr_ratios}
\end{figure}

Table \ref{tab:ch3oh_h2o_ratios_full} summarizes the raw and spatially corrected \ce{CH3OH}/\ce{H2O} column-density ratios in the ice and gas measured toward the five sources. These are compared directly in Figure \ref{fig:raw_corr_ratios}.

\begin{table}[htb!]
\centering
\caption{Raw and spatial-scale-corrected column density ratios of \ce{CH3OH}/\ce{H2O} in the gas and ice toward the same protostellar envelopes.}
\begin{threeparttable}
\begin{tabular}{lcccc}
\toprule
            & \multicolumn{2}{c}{$N(\mathrm{CH_3OH})/N(\mathrm{H_2O})$ gas} & \multicolumn{2}{c}{$N(\mathrm{CH_3OH})/N(\mathrm{H_2O})$ ice} \\
Source      & Raw                       & Corrected                     & Raw               & Corrected \\
\midrule
HOPS108     & $0.16 \pm 0.06$ \tnote{a} & $0.13 \pm 0.05$ \tnote{a}     & $0.11 \pm 0.05$   & $0.14 \pm 0.06$ \\
IRAS2A      & $0.18 \pm 0.07$           & $0.18 \pm 0.07$               & $0.10 \pm 0.04$   & $0.16 \pm 0.06$ \\
BHR71-IRS1  & $0.23 \pm 0.08$           & $0.20 \pm 0.07$               & $0.11 \pm 0.05$   & $0.15 \pm 0.07$ \\
L483        & $0.45 \pm 0.17$           & $0.38 \pm 0.14$               & $0.33 \pm 0.19$   & $0.43 \pm 0.24$ \\
B1-c        & $0.96 \pm 0.35$           & $0.74 \pm 0.27$               & $0.12 \pm 0.15$   & $0.15 \pm 0.05$ \\
\bottomrule
\end{tabular}

\begin{tablenotes}
\footnotesize
\item[a] Gas $N$(\ce{CH3OH}) values derived from optically thin \ce{^{12}CH3OH} transitions.
\end{tablenotes}
\end{threeparttable}
\label{tab:ch3oh_h2o_ratios_full}
\end{table}

\section{The case of B1-c}
\label{app:B1-c}

\subsection{Non-opacity effects are insufficient to explain the B1-c discrepancy}

We considered four classes of effects that could contribute to the B1-c discrepancy. First, the \ce{CH3OH} ice column density could be underestimated because the adopted band strength does not represent the local ice environment. However, \ce{CH3OH} band strengths vary by only $\lesssim30\%$ with ice composition and thermal processing \citep{Kerkhof1999,Luna2018}, far less than the observed fivefold offset.

Second, the adopted \ce{^{12}C}/\ce{^{13}C} ratio may be overestimated if methanol is enriched in \ce{^{13}C}, in which case the \ce{CH3OH} column density inferred from \ce{^{13}CH3OH} would also be overestimated. However, as discussed in Section~\ref{sec:alma_obs}, there is currently little evidence for such enrichment in methanol. Moreover, \ce{^{12}C}/\ce{^{13}C} ratios derived from hot-core emission should be interpreted with caution, as optical depth in the main isotopologue can artificially lower the inferred value. Indeed, although \citet{Busch2025} report low methanol \ce{^{12}C}/\ce{^{13}C} ratios toward several protostars, their \ce{^{13}CH3OH}/\ce{CH3^{18}OH} ratios---including toward B1-c---are consistent with the ISM value. Furthermore, even if such enrichment were present, B1-c does not appear more enriched than the other sources \citep{Brunken2024, Busch2025}, and so it could not explain the discrepancy.

Third, the derived ratio may depend on the assumed excitation temperature ($T_{\rm ex}$). Toward B1-c, the detected \ce{^{13}CH3OH} transitions have upper-level energies approximately twice that of the observed H$_2$$^{18}$O transition ($\sim400$--$450$~K compared with $\sim200$~K). The ratio is therefore more sensitive to $T_{\rm ex}$ than in the other sources, where the water and methanol transitions have more similar upper-level energies. Nevertheless, varying $T_{\rm ex}$ between 100 and 250~K changes the inferred \ce{CH3OH}/\ce{H2O} ratio by at most a factor of 1.5 and cannot reproduce the observed fivefold offset.

Finally, additional methanol formation in the warm gas could elevate the gas-phase \ce{CH3OH}/\ce{H2O} ratio above its ice-phase value. However, no efficient gas-phase formation pathway for methanol is known under hot-core conditions \citep{Garrod2022}, making a genuine methanol enhancement in the warm gas an unlikely explanation.

\subsection{Dust-opacity effects}

The most plausible cause is differential dust obscuration, which preferentially attenuates water emission relative to methanol. The gas-phase methanol- and water-emitting regions are not exactly co-spatial because methanol desorbs at slightly lower temperatures and therefore has a somewhat larger snowline radius than water \citep{Collings2004,Luna2018_des,Wakelam2017}. If optically thick dust extends to scales approaching the water snowline, it obscures a larger fraction of the compact water-emitting region while leaving some of the more extended methanol emission visible, artificially enhancing the inferred \ce{CH3OH}/\ce{H2O} ratio. The strength of this bias depends on the relative locations of the optically thick radius and the two molecular snowlines and is therefore highly dependent on source structure. Still, this is not unheard of: similar effects have been inferred from Very Large Array (VLA) observations of methanol toward the hot core IRAS~4A1 \citep{Lopez-Sepulcre2017,deSimone2020} and invoked to explain the high apparent \ce{CH3OH}/\ce{H2O} ratio measured by the Stratospheric Observatory for Infrared Astronomy (SOFIA) toward the Class~I protostar SVS13-A \citep{DeWitt2026}.

To investigate whether dust opacity can account for the enhanced \ce{CH3OH}/\ce{H2O} column-density ratio observed toward B1-c, we construct a simple toy model of the inner protostellar envelope. The model adopts the same spherically symmetric power-law temperature and density profiles described above for the spatial-scale corrections. Likewise, the gas-phase abundances of \ce{CH3OH} and \ce{H2O} are calculated from the first-order Polanyi-Wigner desorption model described above using the same desorption parameters and warm-up rate. The gas-phase abundance at each radius is obtained directly from the numerically integrated desorption profile evaluated at the local temperature.

For each molecule $i$, the dust-attenuated differential contribution to the column density at radius $r$ is taken to be

\begin{equation}
dN_i^{\rm obs}=n(r)\, X_i(r)\, W_{\rm dust}(r)\, dr
\label{eq:N}
\end{equation}

\noindent where $n(r)$ is the gas density, $X_i(r)$ is the gas-phase abundance relative to \ce{H2}, and $W_{\rm dust}(r)$ is the fraction of the line emission transmitted through the dust continuum.

We explore an idealized prescriptions for the dust transmission where we assume that the continuum is completely opaque inside a radius $r_{\rm cut}$ and that the transmission increases smoothly outside this radius according to

\begin{equation}
W_{\rm dust}(r)=
\begin{cases}
0, & r<r_{\rm cut},\\
1-\exp\left[-\dfrac{r-r_{\rm cut}}{\Delta r}\right],
& r\ge r_{\rm cut}.
\end{cases}
\end{equation}

\noindent where $\Delta r$ is the characteristic recovery length scale. We adopt $\Delta r=10$~au and explore cutoff radii between 10 and 50~au. The same opacity prescription is applied to all five sources.

The observed column density of each molecule is obtained by integrating Equation~\ref{eq:N} over radius. The resulting apparent \ce{CH3OH}/\ce{H2O} column-density ratio is then compared with the intrinsic ratio predicted by the model to quantify the bias introduced by dust opacity. We note that this comparison is not intended to predict the opacity structure of each source, which cannot be uniquely constrained from the available data, but rather to isolate how the relative locations of the opacity cutoff and the molecular snowlines affect each source’s susceptibility to differential obscuration. 

\begin{figure}[htb!]
\centering
\includegraphics[width=\textwidth]{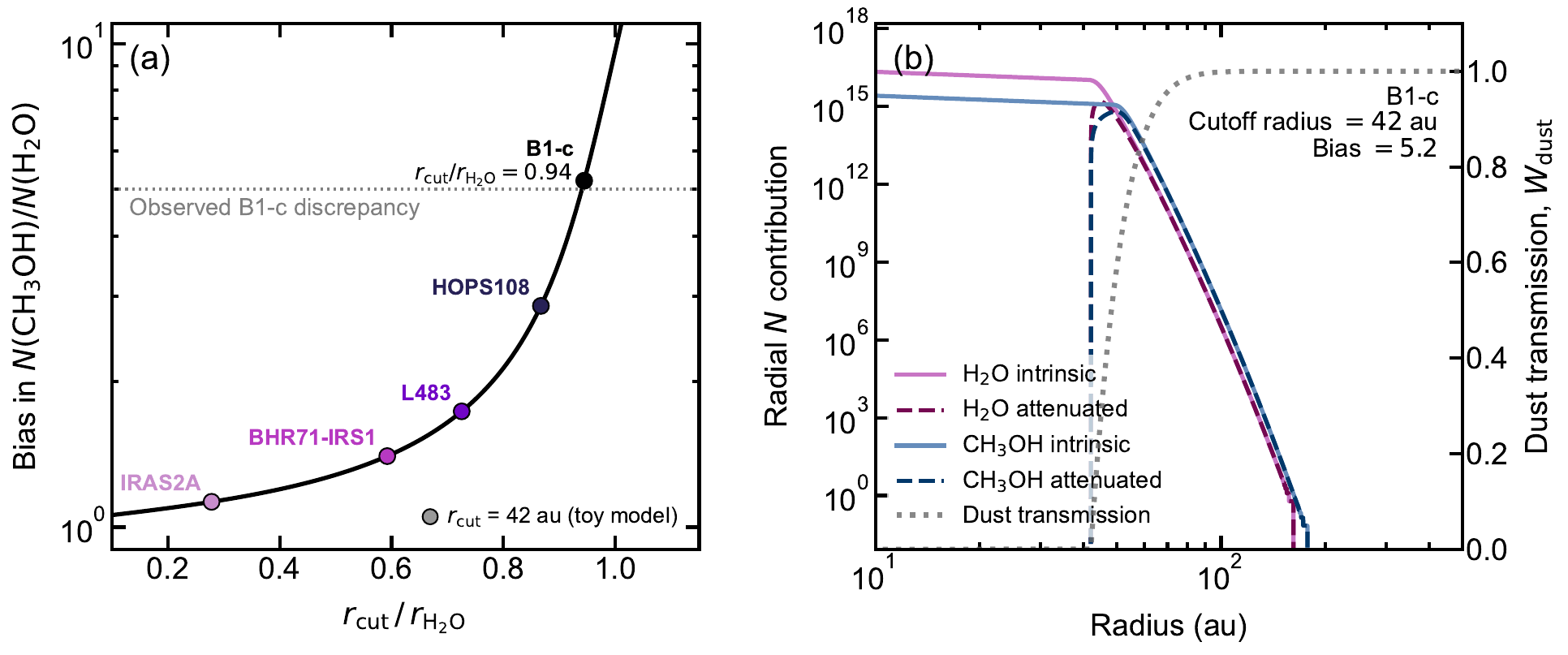}
\caption{(a) Bias in the inferred \ce{CH3OH}/\ce{H2O} column-density ratio as a function of the optically thick cutoff radius normalized to the modeled \ce{H2O} sublimation radius. Circle markers show where each source falls for a cutoff radius of 42~au, which reproduces the observed fivefold discrepancy in B1-c (horizontal dotted line) and is comparable to the ${\sim}40$~au optically thick scale inferred for V883~Ori \citep{Cieza2016}. (b) Intrinsic and dust-attenuated radial contributions to the \ce{H2O} and \ce{CH3OH} column densities toward B1-c for a cutoff radius of 42~au. The dotted gray curve shows the adopted dust-transmission profile.}
\label{fig:dust_effect}
\end{figure}

Figure~\ref{fig:dust_effect}a shows the resulting bias as a function of cutoff radius normalized to the modeled \ce{H2O} sublimation radius, for which all sources follow the same curve. The bias increases steeply as the optically thick region approaches the sublimation radii. For a cutoff radius of 42~au, which reproduces the fivefold discrepancy in B1-c, the \ce{CH3OH}/\ce{H2O} ratio would be enhanced by a factor of 2.9 in HOPS108 and only 1.1--1.7 in the other three sources. This cutoff radius is comparable to the optically thick scale inferred for the outbursting young source V883~Ori \citep[e.g.,][]{Cieza2016, Tobin2023}. Figure~\ref{fig:dust_effect}b shows how the intrinsic and attenuated radial column-density contributions produce this enhancement toward B1-c.

The toy model isolates each source's geometric susceptibility, which is largest for B1-c and HOPS108 because of their compact sublimation regions. Whether this translates into a bias depends on the dust column on these scales. The compact millimeter continuum of the two sources has similar deconvolved sizes (${\sim}76$ and ${\sim}88$~au FWHM), but B1-c is ${\sim}3$ times brighter after distance normalization despite its slightly lower luminosity, pointing to a substantially higher dust column. Thus, B1-c is the source most susceptible to this bias, although the present data cannot establish whether its dust is optically thick on the scales of the \ce{H2O} emission. Longer-wavelength observations, such as with ALMA Band 1 or the VLA, can test this explanation by probing the warm gas at lower dust optical depths.


\bibliography{Biblio}{}
\bibliographystyle{aasjournalv7}



\end{document}